%% file: main.tex
\documentclass[trackchanges,twocolumn,twocolappendix]{aastex701}

\usepackage{graphicx} % Required for inserting images
\usepackage{natbib}
\usepackage{xcolor}
\usepackage{subcaption}
\usepackage{amssymb}
\usepackage{makecell} 
\usepackage{float}
\usepackage[normalem]{ulem}
\usepackage{colortbl}
\usepackage{comment}

\begin{document}

\title{Identifying Expert Labelling for Rubin Difference Detectives}

\author[orcid=0009-0002-9460-9900,sname='Weston']{J. G. Weston}
\affiliation{Astrophysics Research Centre, School of Mathematics and Physics, Queen’s University Belfast, BT7 1NN, UK}
\email[show]{jweston04@qub.ac.uk}  

\author[orcid=0000-0002-5947-2454,sname='Acero-Cuellar']{T. Acero-Cuellar}
\affiliation{University of Delaware, Department of Physics and Astronomy, 217 Sharp Lab, Newark, DE 19716, USA}
\email{placeholder@uni.ac.uk}  

\author[orcid=0000-0002-8229-1731,sname='Smartt']{S. J. Smartt}
\affiliation{Department of Physics, University of Oxford, Keble Road, Oxford, OX1 3RH, UK}
\affiliation{Astrophysics Research Centre, School of Mathematics and Physics, Queen’s University Belfast, BT7 1NN, UK}
\email[]{stephen.smartt@physics.ox.ac.uk }  

\author[orcid=0000-0003-1953-8727,sname='Bianco']{F. Bianco}
\affiliation{University of Delaware, Department of Physics and Astronomy, 217 Sharp Lab, Newark, DE 19716, USA}
\email{placeholder@uni.ac.uk}  

\author[orcid=0000-0001-8018-5348,sname='Bellm']{E. Bellm}
\affiliation{DIRAC Institute, Department of Astronomy, University of Washington, 3910 15th Avenue NE, Seattle, WA 98195, USA}
\email{placeholder@uni.ac.uk}  

\author[orcid=0000-0003-2764-7093,sname='Sako']{M. Sako}
\affiliation{Department of Physics and Astronomy, University of Pennsylvania, 209 South 33rd Street, Philadelphia, PA 19104, USA}
\email[]{placeholder@uni.ac.uk}

\author[orcid=0000-0001-5578-359X,sname='Lintott']{C. Lintott}
\affiliation{Department of Physics, University of Oxford, Keble Road, Oxford, OX1 3RH, UK}
\email[]{placeholder@uni.ac.uk}

\author[orcid=0000-0002-0504-4323,sname='Stevance']{H. F. Stevance}
\affiliation{Department of Physics, University of Oxford, Keble Road, Oxford, OX1 3RH, UK}
\email[]{placeholder@uni.ac.uk}  

\author[orcid=0000-0002-3424-8528,sname='Stoppa']{F. Stoppa}
\affiliation{Department of Physics, University of Oxford, Keble Road, Oxford, OX1 3RH, UK}
\email[]{placeholder@uni.ac.uk}  

\author[orcid=0000-0002-8229-1731,sname='Smith']{K. W. Smith}
\affiliation{Department of Physics, University of Oxford, Keble Road, Oxford, OX1 3RH, UK}
\affiliation{Astrophysics Research Centre, School of Mathematics and Physics, Queen’s University Belfast, BT7 1NN, UK}
\email[]{placeholder@uni.ac.uk}  

\author[orcid=0009-0000-6521-8842,sname='Magill']{D.  Magill}
\affiliation{Astrophysics Research Centre, School of Mathematics and Physics, Queen’s University Belfast, BT7 1NN, UK}
\email[]{placeholder@uni.ac.uk}  

\author[orcid=0009-0005-2916-7001,sname='Eastman']{L. Eastman}
\affiliation{Department of Physics, University of Oxford, Keble Road, Oxford, OX1 3RH, UK}
\email[]{placeholder@uni.ac.uk}  

\author[orcid=0000-0002-6527-1368,sname='Sheng']{X. Sheng}
\affiliation{Astrophysics Research Centre, School of Mathematics and Physics, Queen’s University Belfast, BT7 1NN, UK}
\email[]{placeholder@uni.ac.uk}  

\author[orcid=0000-0002-2555-3192,sname='Nicholl']{M. Nicholl}
\affiliation{Astrophysics Research Centre, School of Mathematics and Physics, Queen’s University Belfast, BT7 1NN, UK}
\email[]{matt.nicholl@qub.ac.uk}  

\author[orcid=0000-0001-8650-9665]{Clare R. Higgs}
\affiliation{NSF National Optical-Infrared Astronomy Research Laboratory, 950 North Cherry Avenue, Tucson, AZ 85719, USA}
\email{clare.higgs@noirlab.edu}

\author[orcid=0000-0002-1125-7384]{Aaron M. Meisner}
\affiliation{NSF National Optical-Infrared Astronomy Research Laboratory, 950 North Cherry Avenue, Tucson, AZ 85719, USA}
\email{aaron.meisner@noirlab.edu}

\begin{abstract}

With the upcoming Legacy Survey of Space and Time (LSST) expected to produce $>>10^6$ transient alerts per night, automated classification is required to accurately filter real alerts for analysis. While expert transient astronomers lack the requisite time to provide enough labelled subjects ($>>10^5$) for reliability factor development, citizen science projects are an effective method of labelling big data in order to generate classifications for machine learning model training sets. A significant drawback is the need to identify high-quality, reliable individuals who provide classifications that align with the ground truth. In addition, for new data, we must  identify these users in cases where the ground truth is not known. Here we demonstrate an approach to mitigate these problems by combining expert and citizen scientist classifications for training data. By comparing the labelling behaviours between expert astronomers and citizen science volunteers we are able to better identify reliable labellers. We demonstrate the use of the Cohen's Kappa metric in identifying expert consensus and measuring the accuracy of volunteers against the resulting expert classifications. We find that experts exhibit self-consistent labelling behaviours, converging towards a similar real/bogus distribution while displaying little change in these behaviours over time. Citizen scientists exhibit a broader range of behaviours, with high-contributing, high-accuracy volunteers displaying learning patterns as they examine more data which allow them to better identify the ground truth. Establishing the proportion of model training data subjects that experts find difficult to classify is important for understanding the performance of the trained reliability factor. 

\end{abstract}

%\keywords{\uat{Galaxies}{573} --- \uat{Cosmology}{343} --- \uat{High Energy astrophysics}{739} --- \uat{Interstellar medium}{847} --- \uat{Stellar astronomy}{1583} --- \uat{Solar physics}{1476}}

\section{Introduction}
\input{Writing/1.0_Introduction/1.0_Introduction}

\section{Methodology}
\input{Writing/2.0_Methodology/2.0_The_Rubin_Reliability_Factor}
\input{Writing/2.0_Methodology/2.1_Zooniverse_Project}
\input{Writing/2.0_Methodology/2.2_Data_Selection}
\input{Writing/2.0_Methodology/2.3_Cohens_Kappa}

\section{Expert Labelling Analysis}

\input{Writing/3.0_Expert_Labelling_Analysis/3.0_Expert_Labelling_Analysis}
\input{Writing/3.0_Expert_Labelling_Analysis/3.1_Analysis_By_User}

\input{Writing/3.0_Expert_Labelling_Analysis/3.2_Analysis_By_Subset}

\input{Writing/3.0_Expert_Labelling_Analysis/3.3_Gold_Standard_Labels}

\section{Citizen Scientist Analysis}
\input{Writing/4.0_Citizen_Scientist_Analysis/4.1_Analysis_By_User}
\input{Writing/4.0_Citizen_Scientist_Analysis/4.2_Analysis_By_Subset}
\input{Writing/4.0_Citizen_Scientist_Analysis/4.3_High_Agreement_Citizen_Scientists}
\input{Writing/4.0_Citizen_Scientist_Analysis/4.4_Labelling_Behaviour_of_Top_Volunteers}
\input{Writing/4.0_Citizen_Scientist_Analysis/4.5_Top_Volunteer_Behaviour_Over_Time}

\input{Writing/4.0_Citizen_Scientist_Analysis/4.6_Recommendations}

\section{Conclusion}
\input{Writing/5.0_Conclusion/5.0_Conclusion}

\begin{acknowledgments}

JW acknowledges a studentship funded by the Leverhulme Trust through the Leverhulme Interdisciplinary Network on Algorithmic Solutions (LINAS) at Queen's University Belfast. SJS and KWS acknowledge support from the Oxford Hintze Centre for Astrophysical Surveys which is funded through generous support from the Hintze Family Charitable Foundation. MN is supported by the European Research Council (ERC) under the European Union’s Horizon 2020 research and innovation programme (grant agreement No.~948381).
SJS and KS acknowledge funding from STFC Grants ST/X001253/1, ST/Y001605/1, and a Royal Society Research Professorship. 

This material is based upon work supported in part by the National Science Foundation through Cooperative Agreements AST-1258333 and AST-2241526 and Cooperative Support Agreements AST-1202910 and 2211468 managed by the Association of Universities for Research in Astronomy (AURA), and the Department of Energy under Contract No. DE-AC02-76SF00515 with the SLAC National Accelerator Laboratory managed by Stanford University. Additional Rubin Observatory funding comes from private donations, grants to universities, and in-kind support from LSST-DA Institutional Members.

This publication is based in part on proprietary Rubin Observatory Legacy Survey of Space and Time (LSST) data, and was prepared in accordance with the Rubin Observatory data rights and access policies. All authors of this publication meet the requirements for co-authorship of proprietary LSST data.

\end{acknowledgments}

\bibliography{References}{}
\bibliographystyle{aasjournalv7}

\end{document}

%% file: Writing/1.0_Introduction/1.0_Introduction.tex
In contemporary surveys, transient alerts are generated by examining their difference image stamps \citep{Lupton1998, Alard2000}. In difference imaging, changes in brightness are tracked between a reference wallpaper (an image of the survey coverage taken at an earlier epoch) and a science image (taken by the survey at a more recent epoch - such as the previous evening). By subtracting one from the other, the resulting image indicates regions of absolute flux where changes in brightness have occurred above a given signal-to-noise ratio (typically $5\sigma$ or greater). The Vera C. Rubin Observatory's Legacy Survey of Space and Time \citep[LSST;][]{Ivezic2019}, which began in July 2026, is expected to produce 7 million of these transient alerts per night, of which it is expected that some fraction will be bogus alerts due to artefacts in the difference imaging process. Astronomers lack the resources to manually analyse every alert for real/bogus features both quickly enough to identify transients for follow-up and at the pace required to keep up with the alert stream. 

Difference images containing real transients typically contain a PSF-like object with a clear change in brightness, or an elongated object in the case of fast moving transients. Bogus alerts arise as a result of poor subtractions during the difference imaging process, leading to features such as diffraction spikes from bright stars, cosmic rays, saturated pixels, or dipoles from high proper motion stars. Such real or bogus features within the difference image are most often identified and extracted by a Convolutional Neural Network (CNN), which takes labelled instances of these triplets (consisting of the science, reference, and difference images) as inputs and learns to identify features for binary classification. CNNs have been applied to difference imaging in various transient surveys and their early adoption showed promise over random forests, demonstrated for example in \cite{Cabrera-Vives2017} and \cite{Wright2017}. This technique is commonly used in the daily operation of wide-field time-domain surveys 
including the Asteroid Terrestrial Impact Last Alert System \citep[ATLAS;][]{Weston2024}, the Panoramic Survey Telescope and Rapid Response System \citep[Pan-STARRS;][]{Wright2017,Fulton2025}, the Zwicky Transient Facility \citep[ZTF;][]{Duev2019} and the Gravitational-wave Optical Transient Observer \citep[GOTO;][]{Killestein2024}. The approach can be applied to only the difference image itself, all three images in the triplet, or just the science and reference images where the CNN learns the difference itself \citep{Acero-Cuellar2023}. 

Citizen science - in which volunteers not necessarily within academia are tasked with aspects of scientific research - has increasingly been used for labelling of astronomical big data. This approach has been successfully utilised to source large numbers of classifications at pace, where researchers would otherwise struggle to source the required effort. 

Initial work in the field applied citizen science labelling to problems such as interstellar dust identification \citep{Westphal2005} and galaxy morphology classifications \citep{Lintott2011}, and has since been applied to various cases in transient astronomy. Galaxy Zoo Supernovae, hosted on the citizen science platform Zooniverse\footnote{https://www.zooniverse.org/}, sought to identify real astrophysical transients from Palomar Transient Facility data and now includes LSST imaging in its stream \citep{Smith2011}. The Supernova Hunters project asked volunteers to review Pan-STARRS difference imaging triplets to identify transients both for live detection and to build labelled datasets \citep{Wright2017}. The Kilonova Seekers project \citep{Killestein2024} applied the same approach for the GOTO survey. For LSST, the Rubin Comet Catchers project\footnote{https://www.zooniverse.org/projects/orionnau/rubin-comet-catchers} has already been applied to use citizen science labelling for the detection of new activity in the pre-existing LSST camera and commissioning camera data. The Rubin Alert Explorers project \footnote{https://www.zooniverse.org/projects/tobiasg/rubin-alert-explorers/} aims to identify transient phenomena in LSST alerts which are periodically released to citizen scientists, and the Blobs and Blurs project \footnote{https://www.zooniverse.org/projects/mike-dot-jones-dot-astro/rubin-blobs-and-blurs} asks citizen scientists to identify blue blobs and diffuse galaxies in Rubin Data Preview 2 \citep{Vera_C_Rubin_Observatory_Team2026-jq}.

While citizen science solves the effort shortage and rapid labelling requirements of survey real/bogus classifier training data development, there is a potential trade-off in labelling accuracy. Many citizen scientists may not be familiar with difference imaging for transient detection, and thus will struggle to replicate the expert classification distribution as accurately. Approaches have been developed to mitigate the impact of inaccurate labels. Firstly, aggregating user labels to achieve a consensus classification can rely on the entire citizen science population to be more accurate than individual volunteers on data containing obvious real or bogus features. For more difficult data, labelling patterns can be extracted at the user level to identify volunteers whose accuracy most closely resembles the expert behaviours. \cite{Killestein2024} injected pre-labelled expert data into the labelling pipeline to identify users with strong precision and recall, identifying a number of `reliable' volunteers. \cite{Marshall2016} applied this approach via a Bayesian methodology, estimating the expected information gain regarding an image's label following the contribution of a specific user.

In the following sections we discuss the need for labelled big data training sets for the development of real/bogus classifiers for LSST. We discuss the methodology of our labelling approaches - both for experts selected from the Queen's University Belfast (QUB) and University of Oxford supernovae research groups, and for citizen scientists. We also highlight the Cohen's Kappa metric \citep{Cohen1960}, its use to measure the stability of the expert-determined consensus, and also measure the citizen science agreement with this truth. We discuss the expert-assigned labels, agreement rates between the eight experts, and their lack of evolution over time. Following this, we discuss the same agreement measurements in the citizen science group, before extracting eight high-contributing volunteers exhibiting high agreement with experts, and examining their behaviours in greater detail to determine how to obtain `expert-like' citizen science labels.

%% file: Writing/2.0_Methodology/2.0_The_Rubin_Reliability_Factor.tex
The Rubin \textit{Reliability Factor} (RF) is a CNN currently trained with a mixture of simulated difference imaging triplets and manually labelled transients \citep{Acero-Cuellar2026}. The input images are 51$\times$51 pixel (approximately $10.2"\times10.2"$) greyscale fits files centred on the potential transient, from which the CNN extracts features to estimate the realness of the object via a score. The score ranges from 0 to 1, with a higher score indicating the alert is more likely to represent a genuine astrophysical transient. 

As of July 2026, alerts passed to the Rubin alert brokers are filtered on a score of 0.5, meaning the least likely real triplets are discarded without manual review. Training of the RF is ongoing, with new iterations being implemented as more high-accuracy labelled data are collected and changes to the input image feature space occur during the commissioning phase. A full description of current efforts to develop and improve the RF can be found in \cite{Acero-Cuellar2026}.

A change in brightness in the difference image is flagged as a potential transient where a region %absolute 
of measured flux is above a signal-to-noise ratio of 5. Before scoring by the RF, several other non-ML filtering steps are applied to ensure the removal of bogus transient alerts, including the removal of off-edge or saturated pixels, and the identification of artificial satellite streaks \citep{RTN-114}. To fully remove these artefacts, example triplets must still be used in reliability factor training. This can be done by identifying examples in the stamps still passed to the current iteration of the model for scoring, having been unsuccessfully removed by prior steps in the pipeline.

%% file: Writing/2.0_Methodology/2.1_Zooniverse_Project.tex
\begin{figure}
    \centering

    \begin{subfigure}{1\columnwidth}
        \centering
        \includegraphics[width=\linewidth]{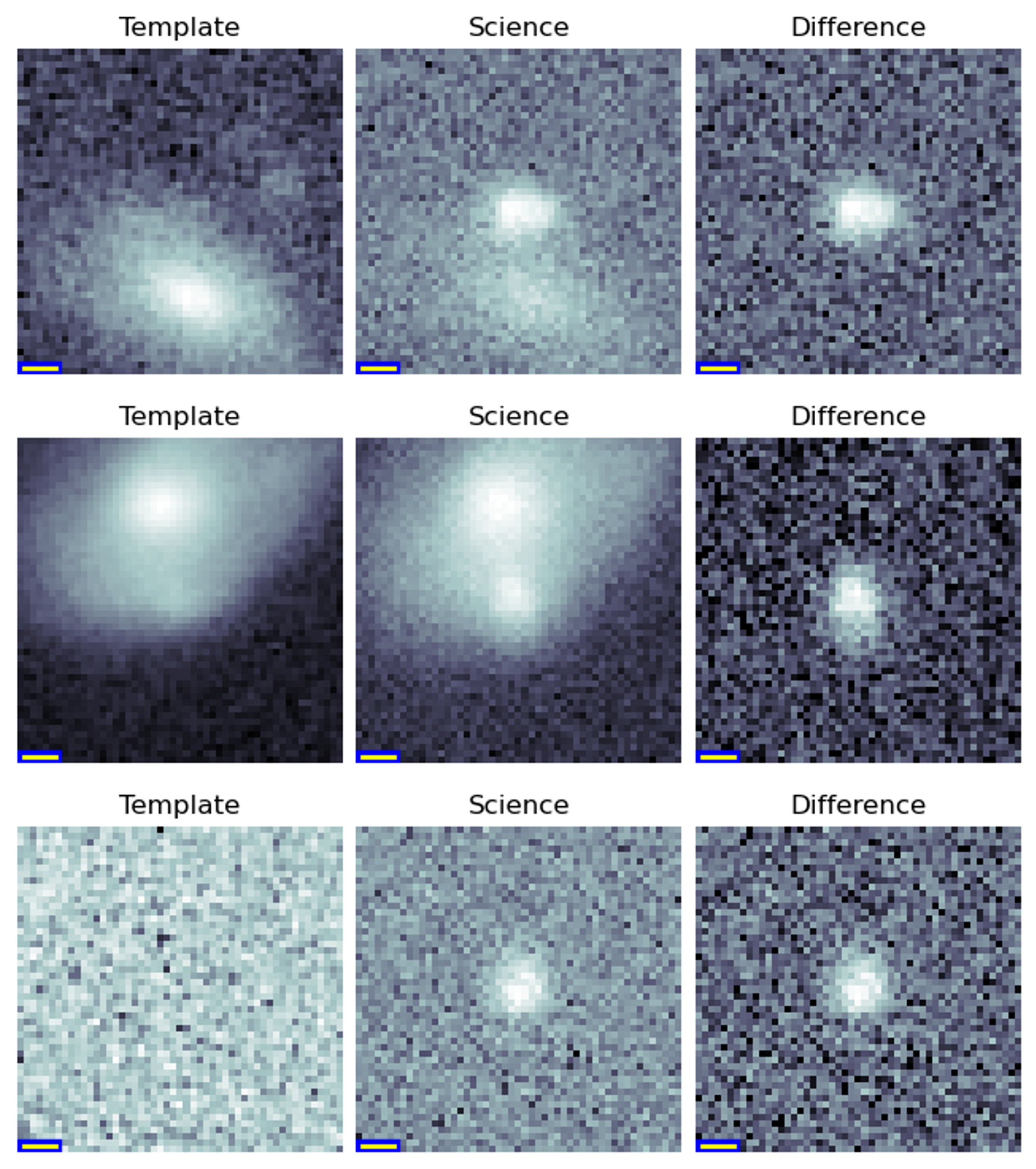}
        \caption{Real image triplets.}
        \label{fig:0301}
    \end{subfigure}

    \begin{subfigure}{1\columnwidth}
        \centering
        \includegraphics[width=\linewidth]{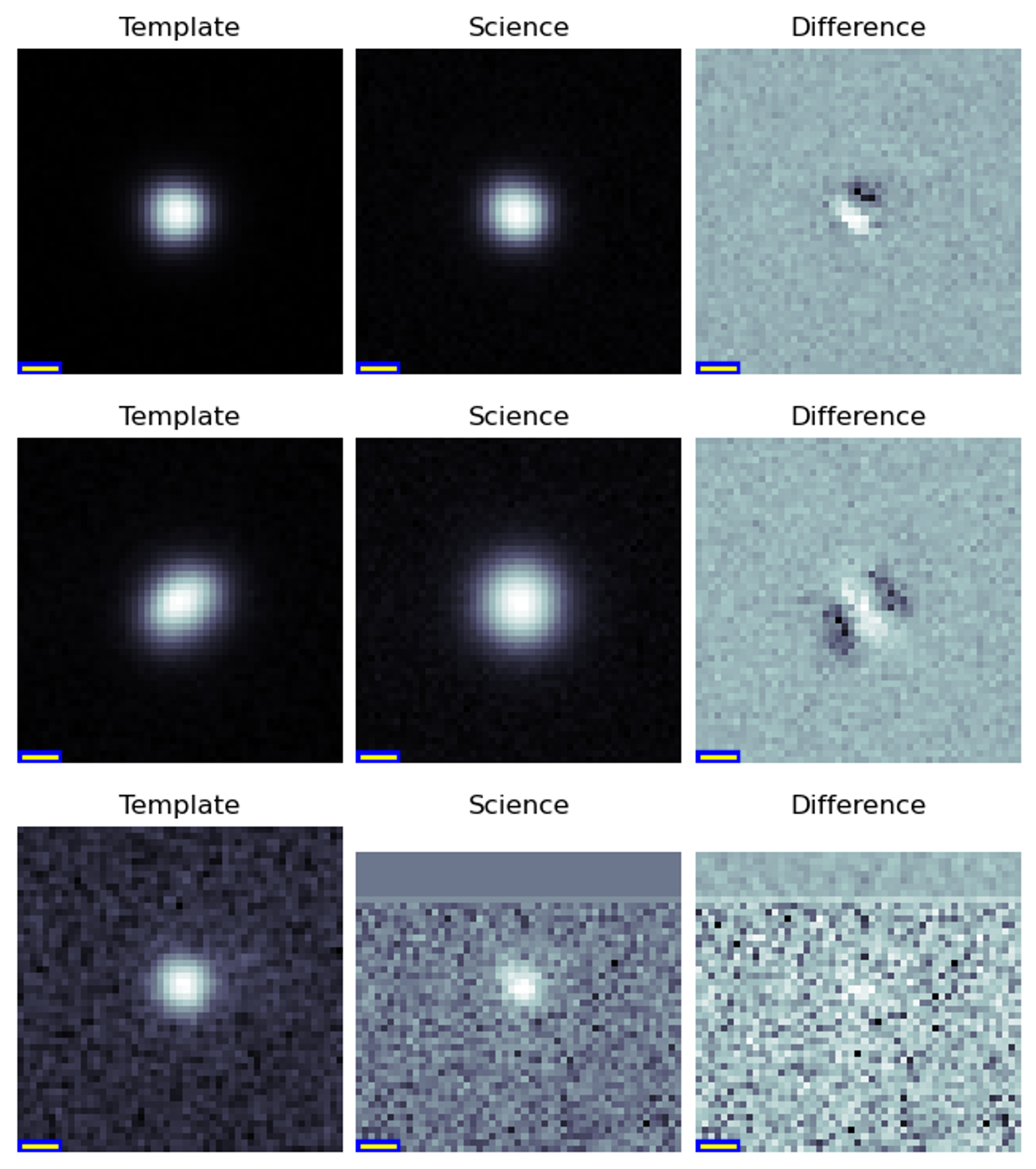}
        \caption{Bogus image triplets.}
        \label{fig:0302}
    \end{subfigure}

    \caption{Example Real and Bogus difference imaging triplets from LSSTCam provided to users for labelling. For both user groups, reals were defined as cleanly subtracted PSF-like objects at the center of the difference image. Stamp IDs in the lower left corner of each image have been hidden.}
    \label{fig:0300}
\end{figure}

\subsection{Rubin Difference Detectives}

The Rubin Difference Detectives Zooniverse Project\footnote{https://www.zooniverse.org/projects/ebellm/rubin-difference-detectives} was launched on 2025 November 11. Users were tasked with the real/bogus classification of LSSTCam \citep{LSSTCam} transient alert images taken during early commissioning. To establish a prior with which to guide their labelling, a tutorial was provided outlining the goal of LSST and the image differencing process. Definitions of Real and Bogus detections were provided:

\begin{itemize}
    \item \textbf{Real:}
    
    \textit{``If you see a clean, star-like object at the center of the difference image. It may be bright (an increase in brightness) or dark (a decrease in brightness).}

    \textit{If you see a clean, star-like object at the center of the difference image and the same object in the science image or the template image.}

    \textit{If you see a clean, star-like object at the center of the three images.''}

    \item \textbf{Bogus:}
    
    \textit{``If you do not see anything in the difference image.}

    \textit{If there is an object at the center, but it has a combination of bright and dark pixels.}

    \textit{If the object is too small compared to what you see in the same region, but in the science or template images.}

    \textit{If you see more than one object.''}
    
\end{itemize}

Examples of each scenario are also provided in the tutorial (Figure \ref{fig:0300}). This tutorial is shown to all new labellers on beginning the project. A more detailed Field Guide is also linked, which provides additional information on difference imaging, types of Real and Bogus images, and a link to the Talk pages on Zooniverse.

A parallel Zooniverse project was launched on 2025 November 11. This project was restricted to eight annotators based in the QUB/Oxford Transient Group with experience in Real/Bogus Factor development and ATLAS/Pan-STARRS operations in the daily inspection of survey stamp triplets. Members of this group ranged from early career (PhD) to late career researchers. These experts were provided with the same ancillary information, including the Field Guide and Tutorial, as the citizen scientists, but discussed the task, information and example stamp triplets provided a week before beginning annotation. 

In both projects, labellers were presented with stamp triplets containing a reference, science and difference image of 51$\times$51 pixels each, and prompted to \textit{``Label the object seen in the center of the difference image as Real or Bogus''}. Labellers were given the options `Real' or `Bogus'; no `Don't Know' option was provided. 

A key difference between the two projects was the approach to contestation. For both projects, a subject was retired if the first two annotations were in agreement. In the case of disagreement for the expert project, the subject would remain in circulation until a third `tie-breaking' label could be assigned, with the subject being retired with the third and final label. For the citizen science project, the subject would be retained for five further labels, with the retired subject being assigned the majority vote. 

Contested subjects then receive a greater diversity of reviewers for the citizen science project. A single tie breaker vote is used for the expert labelling due to a) the anticipated lower degree of contestation amongst experts, and b) the more limited labour of the expert eyeballing group. 

%% file: Writing/2.0_Methodology/2.2_Data_Selection.tex
\subsection{Data Selection}

\input{Tables/3.0_Methodology/3.2_Data_Selection/3.2_Data_Subsets_New}

The first tranche of data released to the citizen science project consisted of six subsets from the following groups:

\begin{itemize}
    \item \textbf{Solar System Matches}: One set of Rubin Alerts cross-matched with an internal Solar System object catalogue, within one arcsecond. Detection observations were taken between 2025/06/04 and 2025/09/06. Solar System cross-matches provide examples of real  transients for the model to learn from during training. The vast majority of these are sufficiently slow moving within the exposures that they are single sources representative of the system delivered point-spread-function.

    \item \textbf{Transient Name Server (TNS) Matches}: Three sets of alerts cross-matched with reported transients on the TNS\footnote{The Transient Name Server, \url{https://www.wis-tns.org}, operated by the IAU, is the official repository for reporting astronomical transients.} up to one year prior to the alert, within one arcsecond. Detection observations were taken between 2025/09/10 and 2025/09/18, 2025/06/04 and 2025/09/06, and 2025/06/04 and 2025/08/14. These subsets provide real explosive transients for the training set data.

    \item \textbf{Gaia Matches}: One set of alerts cross-matched with Gaia star catalogue objects \citep{Gaia2023}, within one arcsecond. Detection observations were taken between 2025/06/04 to 2025/09/06. Gaia cross-matches are extracted for labelling to provide the model with variable stars as real objects.

    \item \textbf{Reliability Factor Subsets}: One set of alerts assigned a Reliability Factor score $0.5 < RF < 0.9$. Detection observations were taken between 2025/06/04 and 2025/08/14. Subjects are selected from the middle of the previous RF score range \citep[with weights calculated on the Rubin Data Preview 1 Data;][]{Acero-Cuellar2026} to provide ambiguous cases that the model struggled to label. Providing more human-validated stamps from this score range will help future Reliability Factors to better separate the real and bogus classes. Additional subsets were required for expert labelling (and potential future citizen science labelling) for alerts assigned a high RF score ($> 0.9$), a low RF score ($<0.1$), or a specific score of $0.48$. The latter score was anomalously assigned to alerts received at the edge of the LSSTCam CCD image by the previous iteration of the RF.
    
\end{itemize}

These data were selected to provide an expected 3:1 ratio of bogus to real triplets in the label, which ensures that any training architecture learns the alert class imbalance while also ensuring there are enough examples of genuine transients to learn features from. The expert project classified a 10\% sample of the subsets above, as well as additional subsets (see Table \ref{tab:0321}). For the construction of the expert data, a random 10\% sample of all subsets was taken. The exceptions to this were where the subset had less than 1000 triplets, in which case all data was used. This provided 105,304 subjects in total for classification. Neither the citizen scientists nor the experts were provided with any information on the particular set from which any individual subject was drawn, and the order of subjects shown to each expert was randomized across the different subsets.

%% file: Tables/3.0_Methodology/3.2_Data_Selection/3.2_Data_Subsets_New.tex
\begin{table*}[!t]
\centering
\caption{Summary of alert subsets and their labelling status. Citizen scientists were provided with every alert triplet from the selected subsets, while experts were provided with either a 10\% random sample or 1000 subjects (whichever was largest).}
\setlength{\tabcolsep}{4pt}
\begin{tabular*}{\textwidth}{@{\extracolsep{\fill}}lccccc@{}}
\hline
\textbf{Subset name} &
\shortstack[l]{\textbf{Subset}\\\textbf{Label}} &
\shortstack[l]{\textbf{Observations}\\\textbf{Start Date}} &
\shortstack[l]{\textbf{Observations}\\\textbf{End Date}} &
\shortstack[l]{\textbf{Citizen scientist}\\\textbf{labelled}} &
\shortstack[l]{\textbf{Expert}\\\textbf{labelled}} \\
\hline
Solar System Matches & B  & 2025/06/04 & 2025/09/06 & 82825 & 4544 \\
Solar System Matches & E & 2025/07/01 & 2025/08/08 &  & 2937 \\
Solar System Matches & G & 2025/09/04 & 2025/09/18 &  & 12 \\
Solar System Matches & H & 2025/09/10 & 2025/09/18 &  & 686 \\
Solar System Matches & I  & 2025/09/19 & 2025/09/25 &  & 1682 \\
TNS Matches & A  & 2025/06/04 & 2025/08/14 & 802 & 401 \\
TNS Matches & B  & 2025/06/04 & 2025/09/06 & 2783 & 1483 \\
TNS Matches & D  & 2025/07/01 & 2025/08/04 & 23 & 17 \\
TNS Matches & G  & 2025/09/04 & 2025/09/09 & 1 & 1 \\
TNS Matches & H  & 2025/09/10 & 2025/09/18 & 185 & 117 \\
Gaia Matches & A & 2025/06/04 & 2025/08/14 &  & 7787 \\
Gaia Matches & B & 2025/06/04 & 2025/09/06 & 83717 & 4637 \\
Gaia Matches & D & 2025/07/01 & 2025/08/04 &  & 3643 \\
Gaia Matches & F & 2025/09/04 & 2025/09/25 &  & 1296 \\
$0.5 < RF < 0.9$ & A & 2025/06/04 & 2025/08/14 & 45010 & 2622 \\
$0.5 < RF < 0.9$ & C & 2025/07/01 & 2025/09/25 &  & 2767 \\
$RF > 0.9$ & A & 2025/06/04 & 2025/08/14 &  & 2486 \\
$RF > 0.9$ & B & 2025/06/04 & 2025/09/06 &  & 2458 \\
$RF > 0.9$ & C & 2025/07/01 & 2025/09/25 &  & 2509 \\
$RF < 0.1$ & A & 2025/06/04 & 2025/08/14 &  & 2686 \\
$RF < 0.1$ & B & 2025/06/04 & 2025/09/06 &  & 2728 \\
$RF < 0.1$ & C & 2025/07/01 & 2025/09/25 &  & 2733 \\
$RF = 0.48$ (edge glitch) & A & 2025/06/04 & 2025/08/14 &  & 1367 \\
$RF = 0.48$ (edge glitch) & B & 2025/06/04 & 2025/09/06 &  & 2179 \\
$RF = 0.48$ (edge glitch) & C & 2025/07/01 & 2025/09/25 &  & 1384 \\
\hline
\end{tabular*}
\label{tab:0321}
\end{table*}

%% file: Writing/2.0_Methodology/2.3_Cohens_Kappa.tex
\subsection{Quantifying agreement between participants}

Cohen's Kappa \citep[$\kappa$;][]{Cohen1960} measures inter-rater agreement for labelling data, correcting for agreement occurring by chance. $\kappa$ is defined as:

\begin{equation}
\kappa = \frac{P_o - P_e}{1 - P_e}
\end{equation}

where $P_o$ is the observed agreement (the fraction of items that both labellers agreed upon), and  $P_e$ is the expected agreement proportion by chance, calculated based on the marginal probabilities of each rater. To compute $P_e$ for two labellers, A and B, with categories $C_1, C_2, \dots, C_k$:

\begin{equation}
P_e = \sum_{i=1}^{k} P_{A,i} \cdot P_{B,i}
\end{equation}

where $P_{J,i}$ is the proportion of items assigned to category $C_i$ by participant $J$. Cohen's Kappa accounts for chance agreement, and accounts for classification tasks where the ratio of labels is intrinsically imbalanced. The value of $\kappa$ ranges from $-1$ to $1$. Suggested interpretation guidelines \citep{Landis1977} are that $0 < \kappa < 0.2$ refers to slight agreement, $0.2 < \kappa < 0.4$ to fair agreement, $0.4 < \kappa < 0.6$ as moderate agreement, $0.6 < \kappa < 0.8$ as substantial agreement, with almost perfect agreement above this.

Cohen's Kappa is designed as a measure of agreement between two raters on the same data. Since the majority of subjects are retired after only two classifications, Cohen's $\kappa$ is the natural choice; other metrics which measures reliability across multiple raters simultaneously, such as Fleiss' $\kappa$ \citep{Fleiss1971}, are less applicable here given that most subjects receive exactly two labels from two different labellers.

%% file: Writing/3.0_Expert_Labelling_Analysis/3.0_Expert_Labelling_Analysis.tex
The Rubin Difference Detectives `Expert' Zooniverse project was launched on 2025 November 17, and ran until 2026 February 16. In that time, 154,498 labels were obtained, from which 113,296 were used to retire 55,117 subjects.  8 experts contributed a median of $16,046^{+21,835}_{-10,505}$ classifications per user.

%% file: Writing/3.0_Expert_Labelling_Analysis/3.1_Analysis_By_User.tex
\subsection{Analysis By User}

\begin{figure}
\centering
 \includegraphics[width=1\columnwidth]{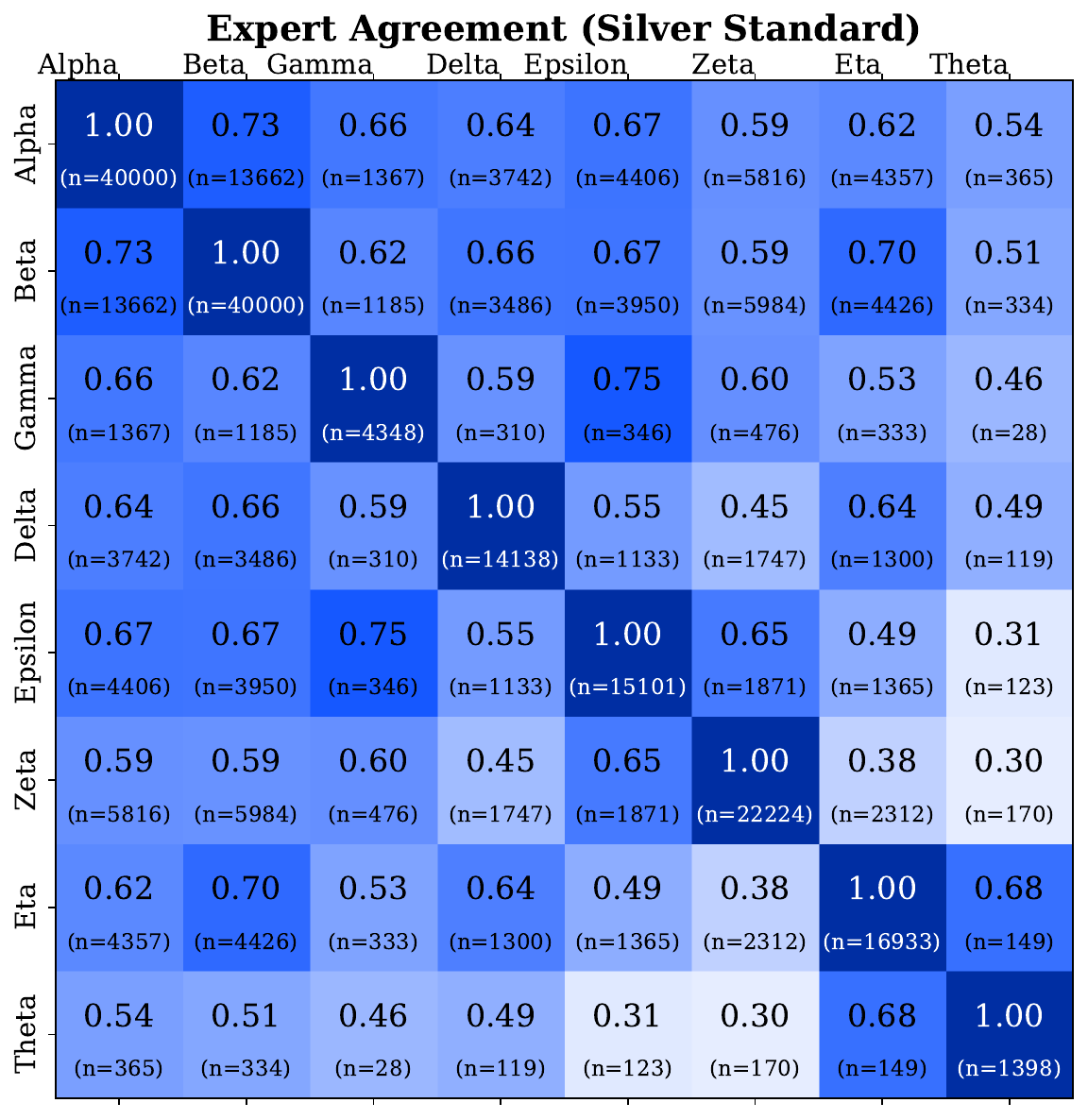}
 \caption{Cohen's $\kappa$ matrix for expert labellers. Experts exhibited high pairwise agreement, with many exhibiting substantial agreement ($\kappa \ge 0.6$) or higher. Users Alpha through Epsilon in particular exhibit high pairwise agreement ($\kappa > 0.5$), with agreement less common in Users Zeta, Eta and Theta.}
 \label{fig:0411}
\end{figure}

To establish the stability of the expert-set consensus we examine pairwise $\kappa$ values between each pair of experts. Each expert contributed between 1000 and 40,000 classifications for different subjects. Overall we see a high level of agreement across users even prior to any filtering on $\kappa$ (Figure \ref{fig:0411}). We refer to these unfiltered labels as the `Silver Standard'. The highest-agreement pair agreed on the classification of a subject 90.5\% of the time, corresponding to a $\kappa$ of 0.75 (substantial agreement). The lowest-agreement pair, Users Zeta and Theta, agreed 61.2\% of the time corresponding to a $\kappa$ of 0.30 (fair agreement). Users Alpha and Beta, who contributed the highest number of classifications and the most pairwise classifications, showed substantial agreement ($\kappa > 0.6$) with each other and most other experts. Of the seventeen pairs (of twenty-eight) with more than 1,000 joint classifications, only five have less than substantial agreement, and only one with less than moderate agreement.

Users Gamma and Theta contribute the fewest number of joint classifications (28) with a $\kappa$ of 0.46. While Users Eta and Theta have high $\kappa$ of 0.68, this is calculated on relatively few joint classifications (149), and both experts tend to show less agreement in other pairings. It is important to note then that a high agreement is not in itself a measure of convergence to the group consensus; a pair may agree with each other while disagreeing with the broader consensus. With additional expert pairings we see that the agreement between Users Eta and Theta reflects similar labelling behaviours between those two users, but not convergence with the rest of the group.

We note the existence of two subgroups when interpreting this agreement. Users Alpha, Beta, Gamma, Delta and Epsilon largely have substantial agreement ($\kappa > \sim0.6$) with each other, and fair to moderate ($\sim0.3 < \kappa < \sim0.6$) with Users Zeta, Eta and Theta. A more stable consensus (i.e. with fewer contested subjects) may be reached by filtering for pairwise $\kappa$ above a given threshold, where that $\kappa$ has been calculated on a sufficient number of joint classifications. This risks however removing ambiguous subjects from the dataset where experts may genuinely struggle to converge to agreement despite similar labelling heuristics, but which are still useful for model training. 

\begin{figure}
\centering
 \includegraphics[width=1\columnwidth]{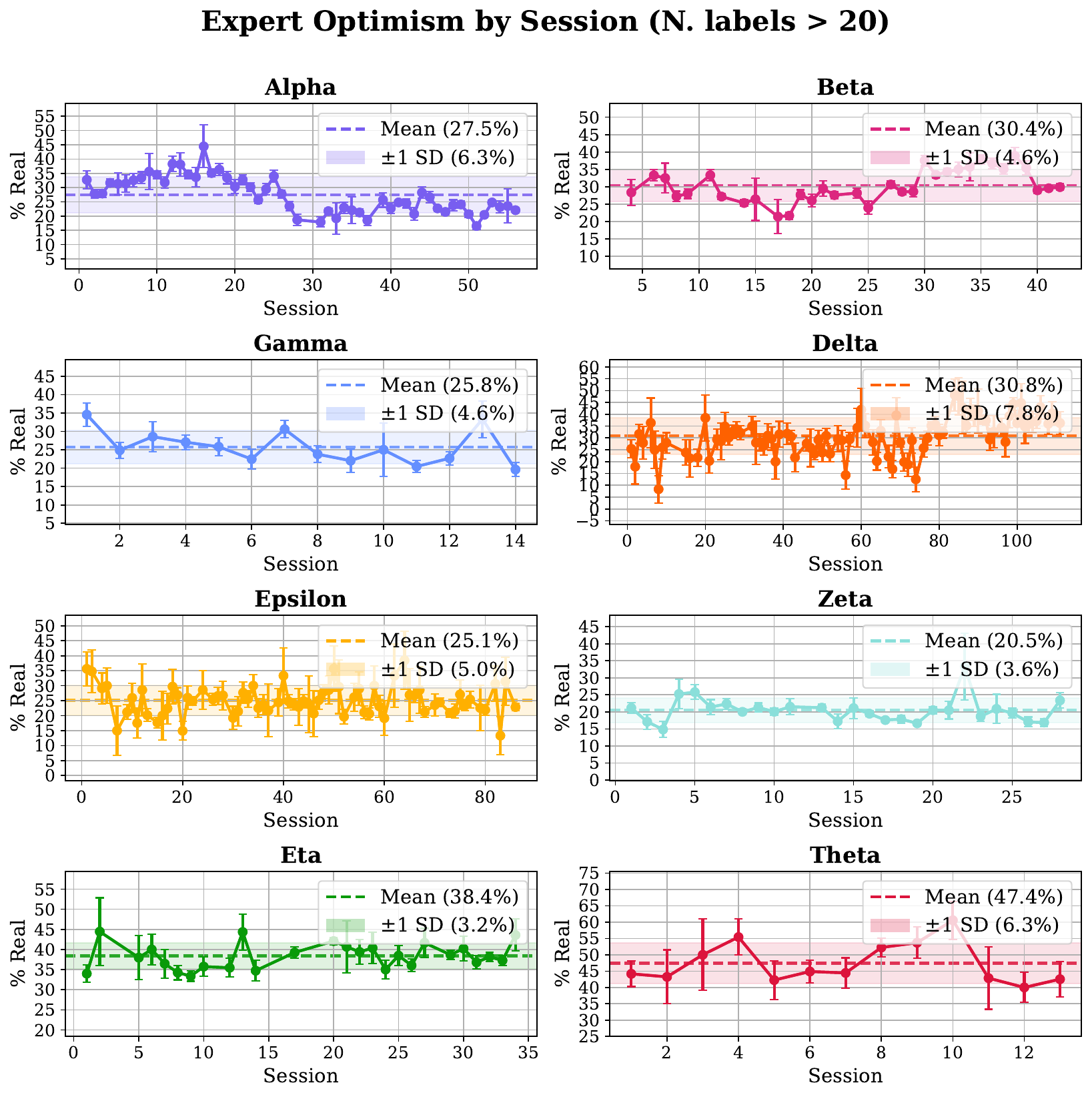}
 \caption{Expert optimism by session. Users Alpha through Epsilon maintain similar optimisms, with $\sim25\%$ to $\sim30\%$ of subjects labelled as real. While Users Zeta, Eta and Theta diverge from this consensus, experts tend not to change their optimism over time.}
 \label{fig:0412}
\end{figure}

\begin{figure}
    \centering

    \begin{subfigure}{1\columnwidth}
        \centering
        \includegraphics[width=\linewidth]{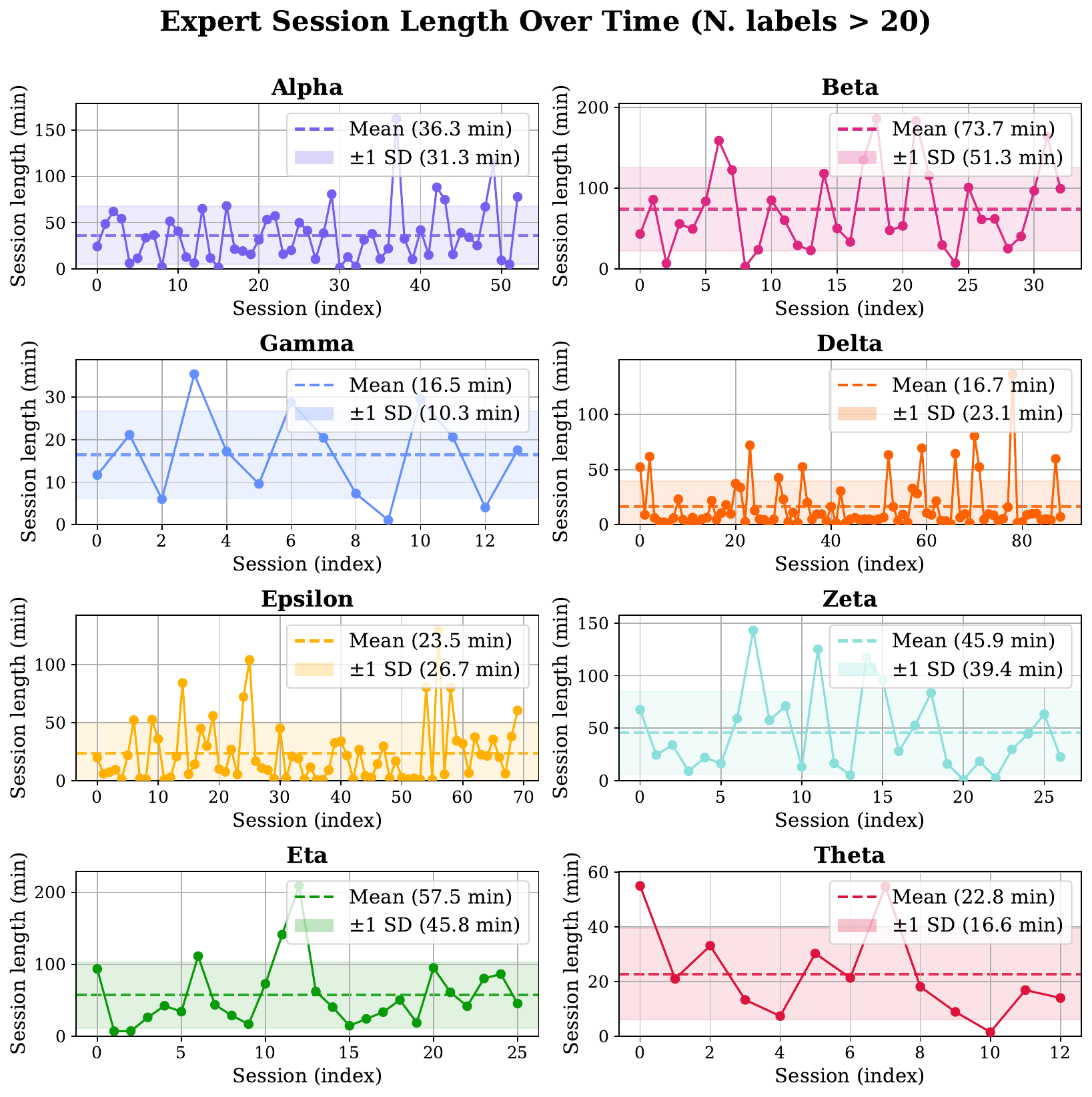}
        \caption{Classifications per session over time for experts.}
        \label{fig:0413a}
    \end{subfigure}

    \begin{subfigure}{1\columnwidth}
        \centering
        \includegraphics[width=\linewidth]{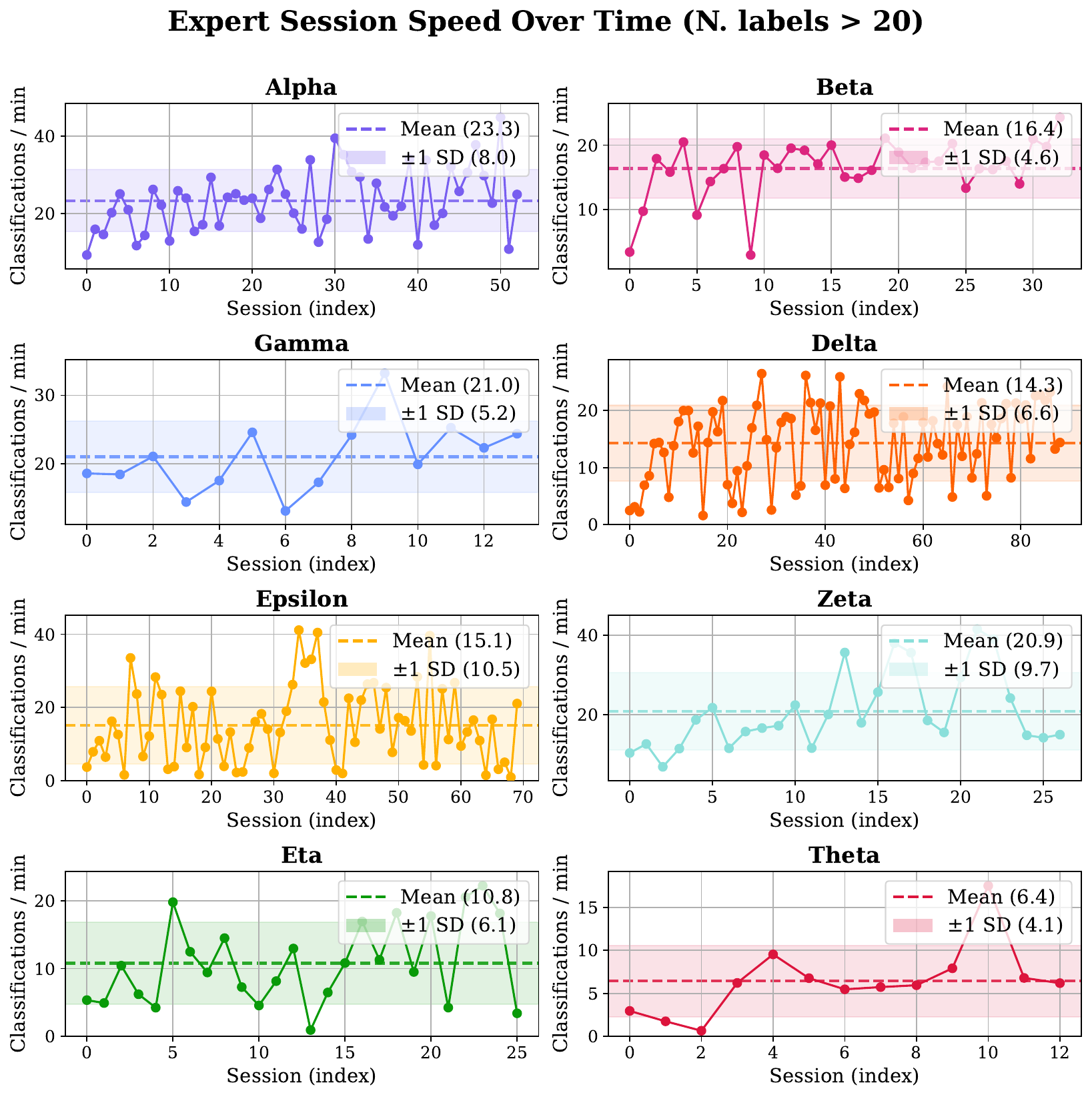}
        \caption{Classification speed over time for experts.}
        \label{fig:0414}
    \end{subfigure}

    \caption{Total session labels and classification speed over time for expert labellers. Experts display a wide range of session behaviours, with large standard deviations in both speed and number of classifications provided per session. Individual session speeds do not appear to influence optimism, nor do the number of classifications made in a session.}
    \label{fig:0413}
\end{figure}

We can further examine the stability of the expert consensus by examining the percentage of subjects each expert classified as real, which we refer to as the expert optimism. The optimism varies from $20\%$ to $47\%$ between the least and most optimistic expert. We also examine how the optimism of each User varies across their individual labelling ``sessions''(Figure \ref{fig:0412}). We define a session as any period of labelling where an expert a) labelled ten or more subjects and b) did no labelling for thirty minutes before the first label, or after the final label. Users who have a low number of classifications per session have the highest noise in their optimism, but most users show no change to their rate of Real labels over time. Users Alpha, Beta and Delta show the clearest change to optimism over time, with User Alpha becoming less optimistic and Users Beta and Delta becoming more optimistic. We also see a `grouping' of Users Alpha, Beta, Gamma, Delta and Epsilon in terms of optimism ($\sim 25-30\%$), whereas Users Zeta, Eta and Theta diverge further from this range.

We found no significant correlation between the session length and optimism. The majority of sessions saw a high variance in the number of classifications contributed, with a large variance across all users (Figure \ref{fig:0413}). Experts varied between high and low volume sessions. For example, User Beta tended to larger sessions ($>500$), while User Epsilon contributed labels in a greater number of low-volume sessions ($\sim200$). This lower volume per session can be observed as the noise in their optimism (Figure \ref{fig:0412}). Filtering on sessions with more classifications would yield a lower variance in expert optimism by session for most experts. Faster labelling saw a slight decrease in optimism for experts, though most sessions saw a classification speed of less than 20 labels per minute. Experts who tended to make faster classifications were more pessimistic. Prior knowledge that the majority of image stamps will be bogus detections may encourage expert labellers to default to bogus more than citizen science labellers.

Experts exhibit high agreement and consistent labelling behaviours. This allows us to state that the consensus of the corresponding classification set is stable even prior to any filtering on metrics such as $\kappa$. The final classifications are largely independent of which pair of experts provided the labels for a given subject and the time at which they provided them. While some experts show divergent behaviours from the majority, the number of subjects from low-agreement users remains low. Of the $\sim 55,000$ subjects retired by the group, only $\sim 2600$ ($5\%$) were retired by pairs with less than moderate agreement.

%% file: Writing/3.0_Expert_Labelling_Analysis/3.2_Analysis_By_Subset.tex
\subsection{Analysis By Subset}

%\textbf{The percentage of real objects across the sample is 28\% (Figure \ref{fig:0421}).} The percentage of real objects is largely bolstered by the inclusion of the TNS and Solar System matches. 

\begin{figure}[!t]
\centering
 \includegraphics[width=1\columnwidth]{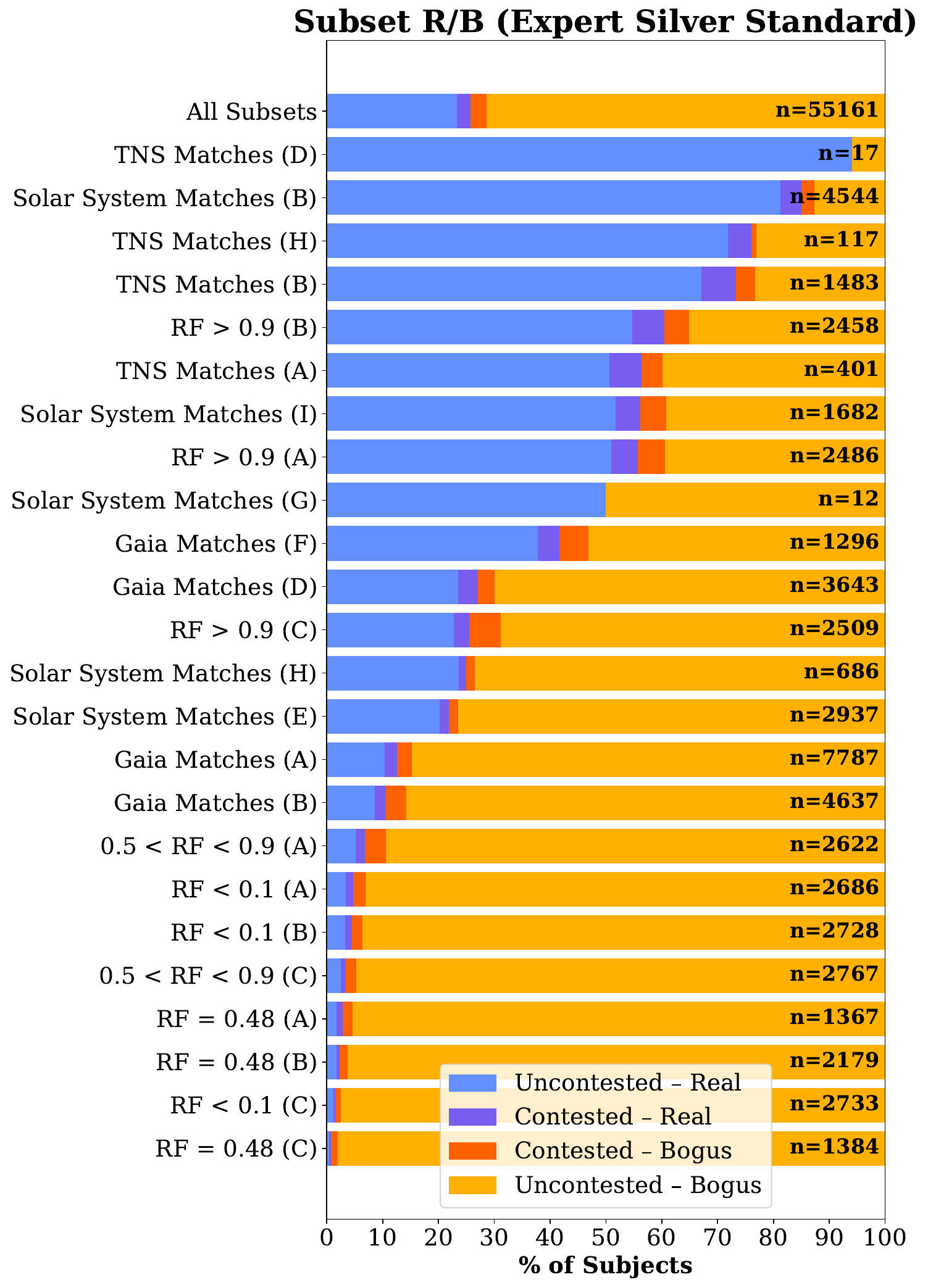}
 \caption{Subset R/B distribution for expert labellers. The sample provides training data for reliability factor classification representative of the class imbalance while also providing the model with enough real subjects to learn features from. In addition, there is a 7\% rate of contestation providing ambiguous subjects for the classifier. While this percentage is evenly split between real and bogus subjects, a higher percentage of real image triplets are ambiguous (i.e. difficult to label).}
 \label{fig:0421}
\end{figure}

Examining the retired subjects from the expert sample, we find that the percentage of real objects is 28\% (Figure \ref{fig:0421}). However, the real fraction differs between the subsets from which the data were selected. Of nine subsets where the \% of real subjects is greater than 50\%, four have fewer than 500 subjects. Of the sixteen subsets with a majority of bogus subjects, only one has fewer than a thousand subjects overall. This is largely driven by the inclusion of certain TNS and Solar System subsets. We see that the initial Reliability Factor is informative; RFs lower than 0.1 and RFs equalling 0.48 have the highest percentage of bogus subjects (the latter being detections made within ten pixels of the chip edge which have NaN values in the image as a result).

We note also that the ratio of \textit{contested} real/bogus subjects is dependent on subset. Subsets with a majority of real subjects are more likely to contain contested real than contested bogus subjects. Likewise, subsets that are majority bogus are more likely to contain contested bogus subjects. Additionally, the percentage of contested retirements decreases as the percentage of Bogus retirements increases. The consistent behaviour both across and within subsets indicates that contested subjects are genuinely ambiguous/difficult cases, and that bogus subjects are generally easier to identify than real ones. 

We find that Solar System and TNS cross-matches still produce bogus subjects. Cross-matching was carried out within 1 arcsecond against an internal Solar System database, the TNS server and Gaia variable stars catalogue. It would be expected that the majority of subjects in these subsets would be Real, however, only seven of thirteen contain a majority Real population. Examination of the Solar System subjects indicates that subsets B, G, H and I contain low signal to noise images. In part, the high bogus rate may be due to faint solar system objects failing to show up in the image stamps. Subset E has a high signal to noise, with most bogus subjects appearing as dipoles in the difference images. We also observe a small number of duplicate subjects in subsets filtered on the reliability factor, which may inflate the total percentage of bogus subjects across the sample.

The low rates of contestation by subset, as well as the 3:1 bogus to real ratio of subjects, indicates that there is consensus on the data as labelled by experts that is both stable and meets the expected class distribution for Rubin RF development. With low levels of disagreement by expert pairs, and similar labelling behaviours, the expert consensus labels (the final classification for each individual triplet stamp) can be reasonably used as a measure of accuracy for citizen science volunteers.

%% file: Writing/3.0_Expert_Labelling_Analysis/3.3_Gold_Standard_Labels.tex
\subsection{Gold Standard Labels}

\begin{figure}[!t]
\centering
 \includegraphics[width=1\columnwidth]{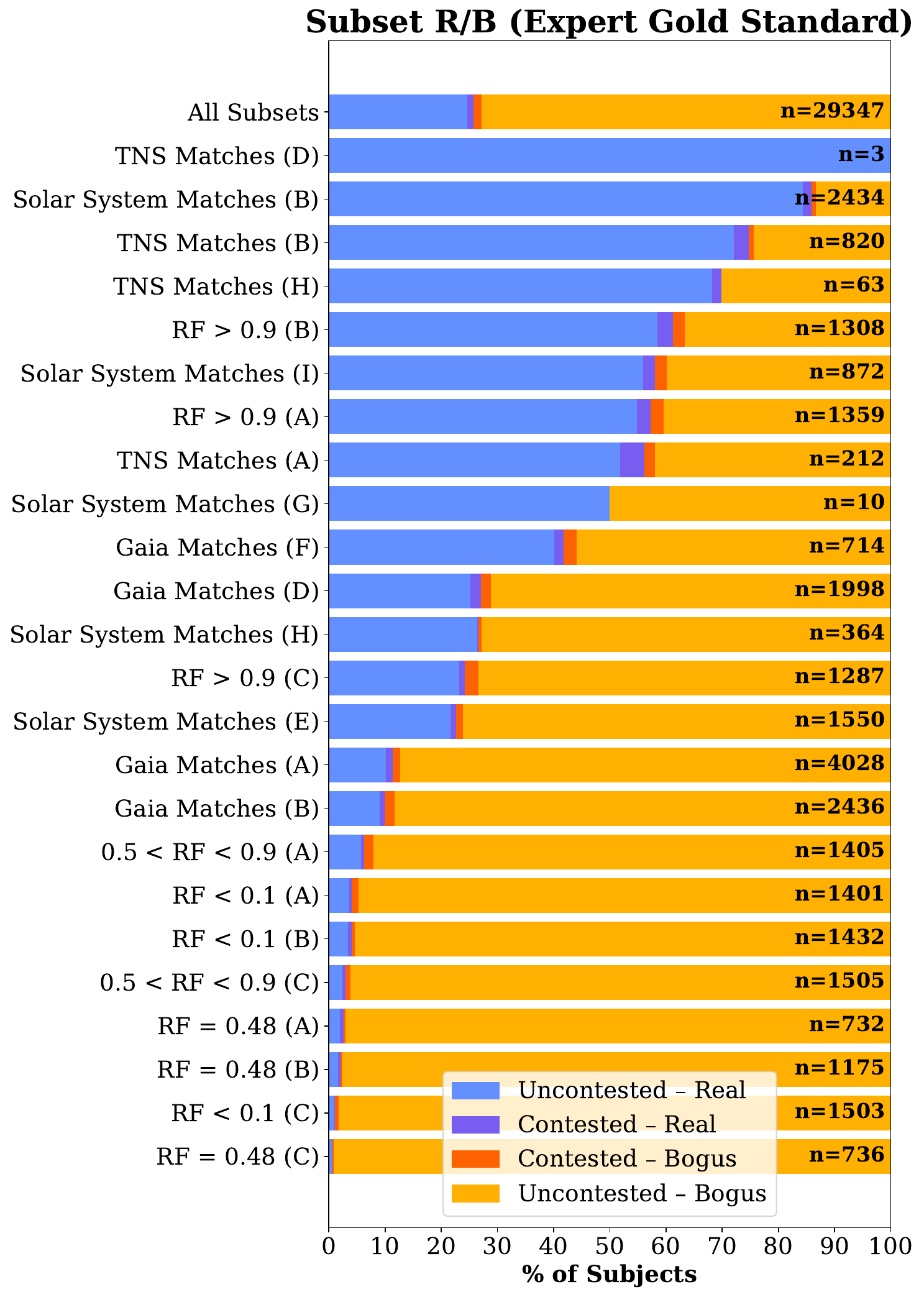}
 \caption{Subset R/B distribution for expert labellers Alpha through Epsilon. The contestation rate has dropped from 7\% to 4\% with the exclusion of labels from Users Zeta, Eta and Theta, though the real/bogus distribution remains the same (some subsets moving due to low volumes).}
 \label{fig:0432}
\end{figure}

We extract `Gold Standard' labels from Users Alpha, Beta, Gamma, Delta and Epsilon for subsets used in the citizen science labelling (Figure \ref{fig:0411}). These users contribute the majority of pairwise labelling, exhibit high agreement across each pair, and remain within a $\sim5\%$ range of optimism (\ref{fig:0412}). This totals 29,347 retired objects across six subsets, with 28\% Real subjects (Figure \ref{fig:0432}). While the level of contestation across all subjects decreases with filtering, the percentage of real subjects remains the same. The smallest subsets sees the biggest change in percentage Real, as expected, with a decrease in contested subjects. Population changes across subsets otherwise remain minimal, with contestation decreasing evenly in all subsets except for TNS matches. Though Users Zeta, Eta and Theta do show a difference in optimism to the rest of the group, and show lower rates of agreement with each other and the rest of the group, the degree of agreement remains high and the real/bogus distribution of retired subjects remains consistent. Similar diverging behaviour between expert labellers has been identified in other studies \citep{Lahav1996}, where systematic differences existed between labellers despite each applying a consistent internal standard. Though experts do not necessarily converge on a single consensus, such disagreement may be more an indicator of differing heuristics than of error.

%% file: Writing/4.0_Citizen_Scientist_Analysis/4.1_Analysis_By_User.tex
The Rubin Difference Detectives Citizen Science Zooniverse project was launched on 2025 November 11, and ran until 2026 January 21. In that time, a total of 215,345 subjects were retired with $\sim 900,000$ total classifications. This version of the project was publicly available and allowed for labels from any user; in total, 2600 volunteers provided classifications with a median contribution of $15^{+102}_{-13}$ classifications per user.

\subsection{Analysis By User}

\begin{figure}[t]
    \centering
    \begin{subfigure}{1\columnwidth}
        \centering
        \includegraphics[width=\linewidth]{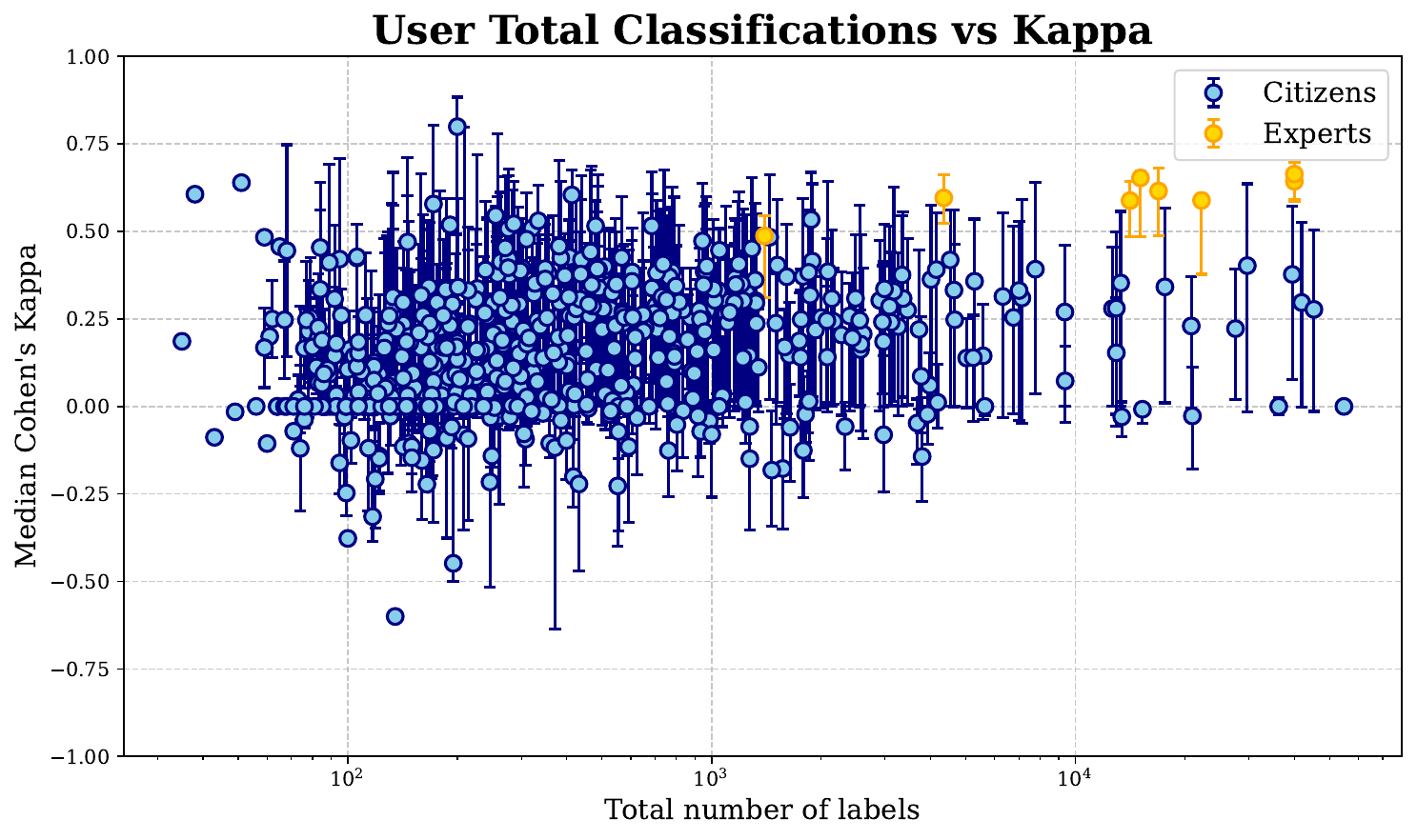}
        \caption{Cohen's $\kappa$ for citizen scientists.}
        \label{fig:0510}
    \end{subfigure}

    \begin{subfigure}{1\columnwidth}
        \centering
        \includegraphics[width=\linewidth]{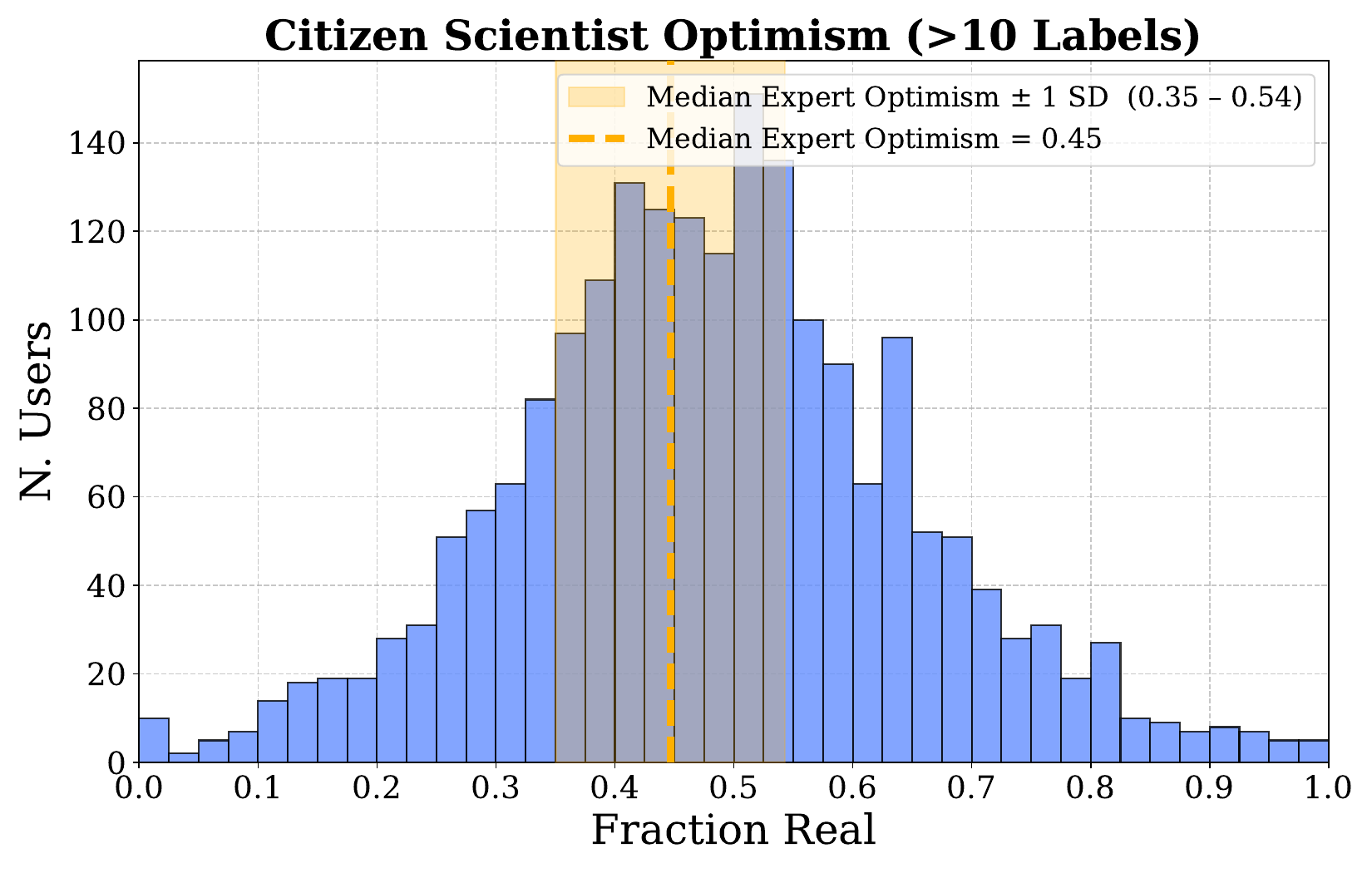}
        \caption{Optimism for citizen scientists.}
        \label{fig:0511}
    \end{subfigure}

    \caption{Agreement and optimism metrics for citizen scientist labellers who contributed to more than 10 classifications. Citizen scientists exhibit a wider range of dis/agreement with each other (blue) compared to experts with each other (gold), which is reflected in their wider range of optimism. With experts converging to a similar optimism, their median agreements are higher.}
    \label{fig:0511a}
\end{figure}

We calculate $\kappa$ for each citizen scientist against every other citizen scientist for which a joint classification exists, and take the median value $\kappa_{\rm CS}$ as a measure of their average agreement against every other citizen scientist. Examination of this median $\kappa_{\rm CS}$ shows varying levels of agreement across citizen scientists (Figure \ref{fig:0510}). While the highest $\kappa_{\rm CS}$ in the dataset -- corresponding to the `most agreeable' user -- was 0.8, the large standard deviation indicates a variety of user behaviours with differing heuristics. Several users have negative $\kappa_{\rm CS}$ values, indicating systematic disagreement. Overall the contribution of citizen scientists (the number of classifications per user) shows a weak correlation with their agreement level (Spearman $r = 0.32$, $p < 0.001$) with the rest of the population.  We might expect high-contributing users, those that have put in significant effort to classify, to differ in their median $\kappa_{\rm CS}$. However they too fall between $0 < \kappa_{\rm CS} < 0.5$ (none to moderate agreement), similar to the bulk of users. We observe several users with a high classification count but $\kappa_{\rm CS} \sim 0$; further inspection shows that these users overwhelmingly classify subjects as only real or only bogus such that all cases of agreement with other users are simply down to chance.

The median optimism for citizen scientists is 50\%, compared to 43\% for experts on the same subsets (Figure \ref{fig:0511}). As expected, citizen scientists show a much broader range of optimism than experts, with many users showing 100\% or 0\% optimism. While citizen scientists are more optimistic as a group, there may also be a lack of prior knowledge for the majority, who assume a 50-50 distribution for a binary classification task. Most sessions saw a classification speed of less than 20 labels per minute. As the classification speed increases beyond this, citizen scientists increasingly labelled subjects as Bogus.

\begin{figure}[t]
\centering

\begin{subfigure}{0.95\columnwidth}
    \centering
    \includegraphics[width=\linewidth]{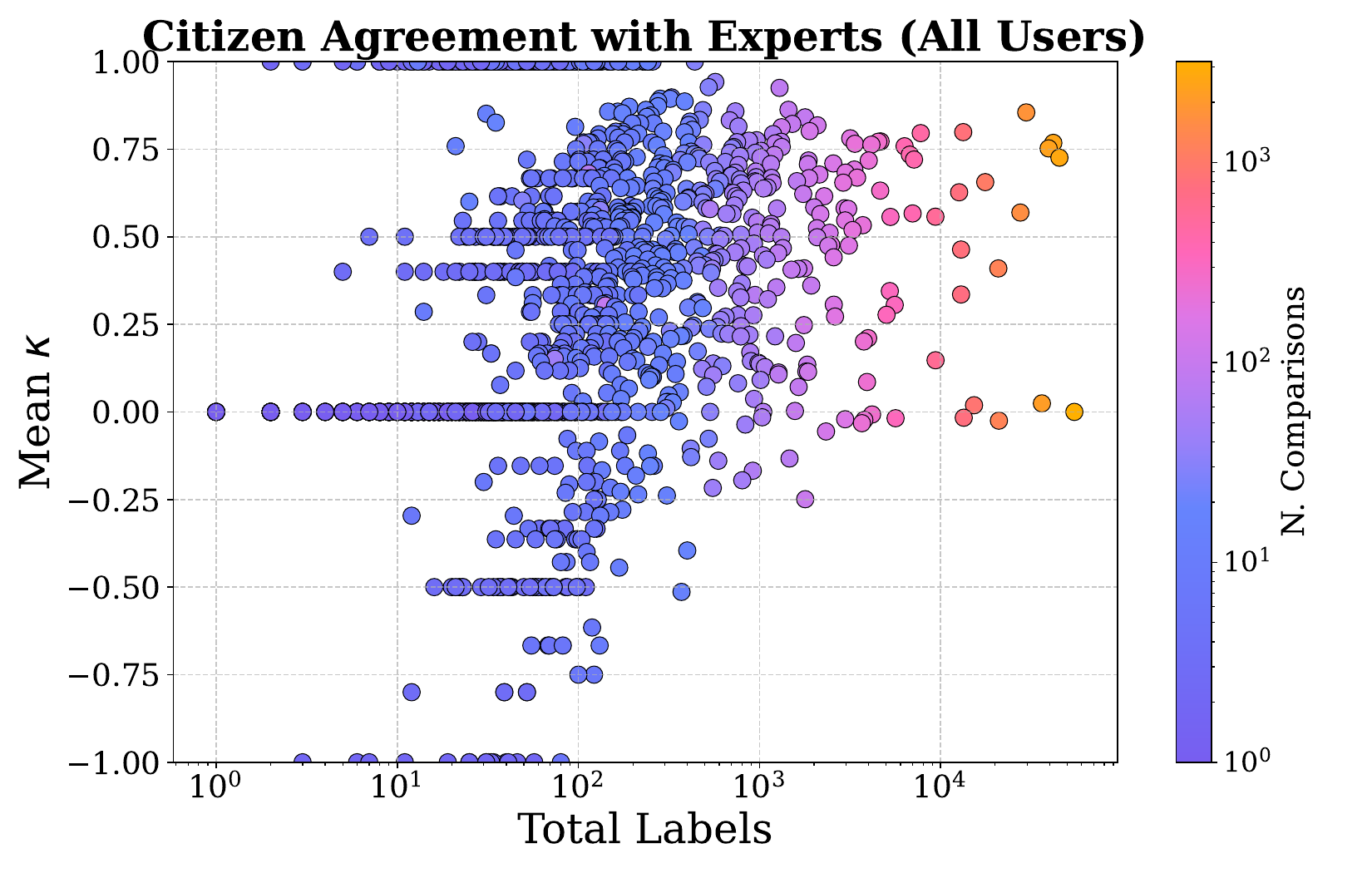}
    \caption{All users.}
    \label{fig:sub1}
\end{subfigure}

\begin{subfigure}{0.95\columnwidth}
    \centering
    \includegraphics[width=\linewidth]{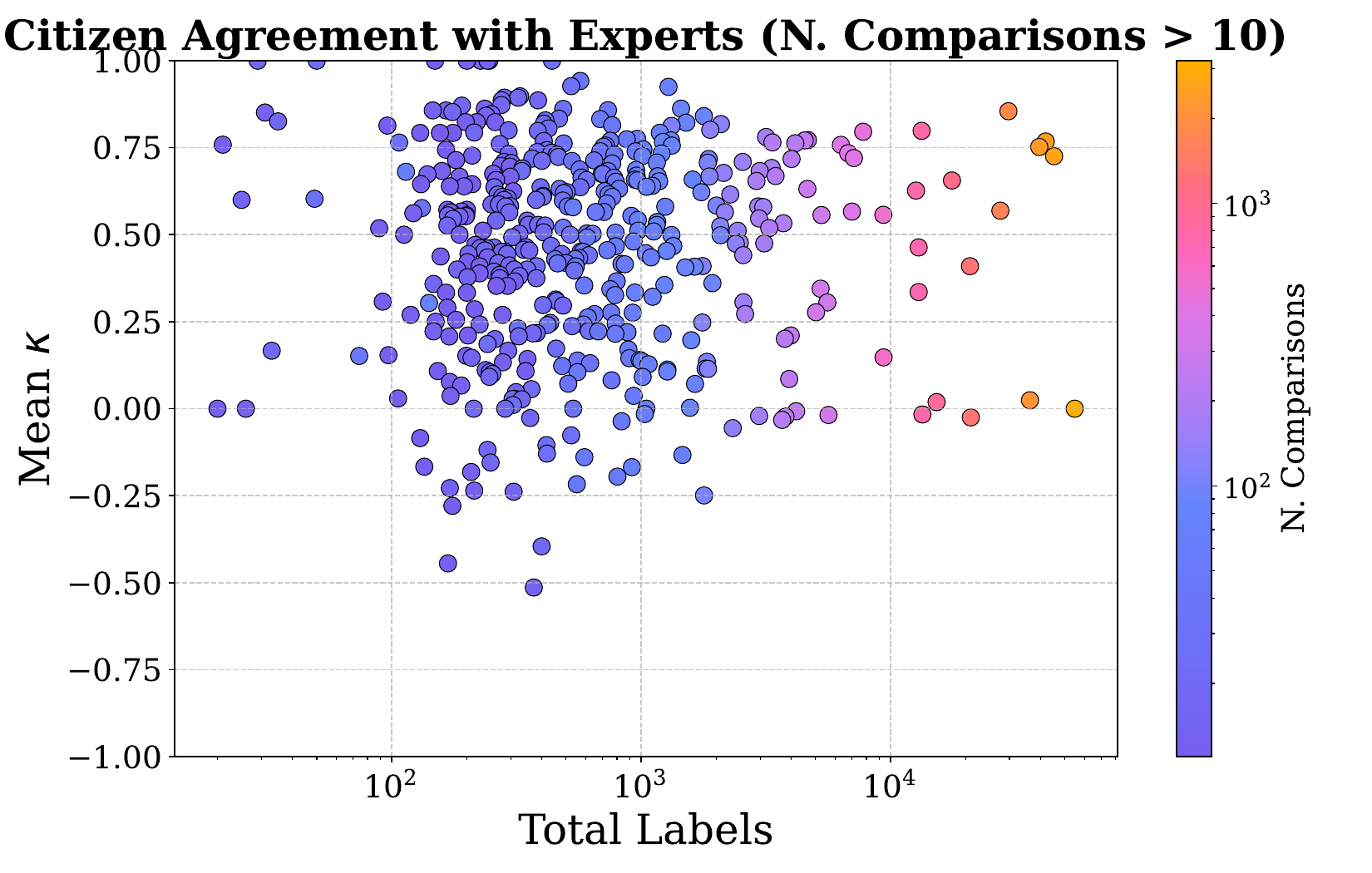}
    \caption{Users with more than 10 overlapping subjects with experts.}
    \label{fig:sub3}
\end{subfigure}

\begin{subfigure}{0.95\columnwidth}
    \centering
    \includegraphics[width=\linewidth]{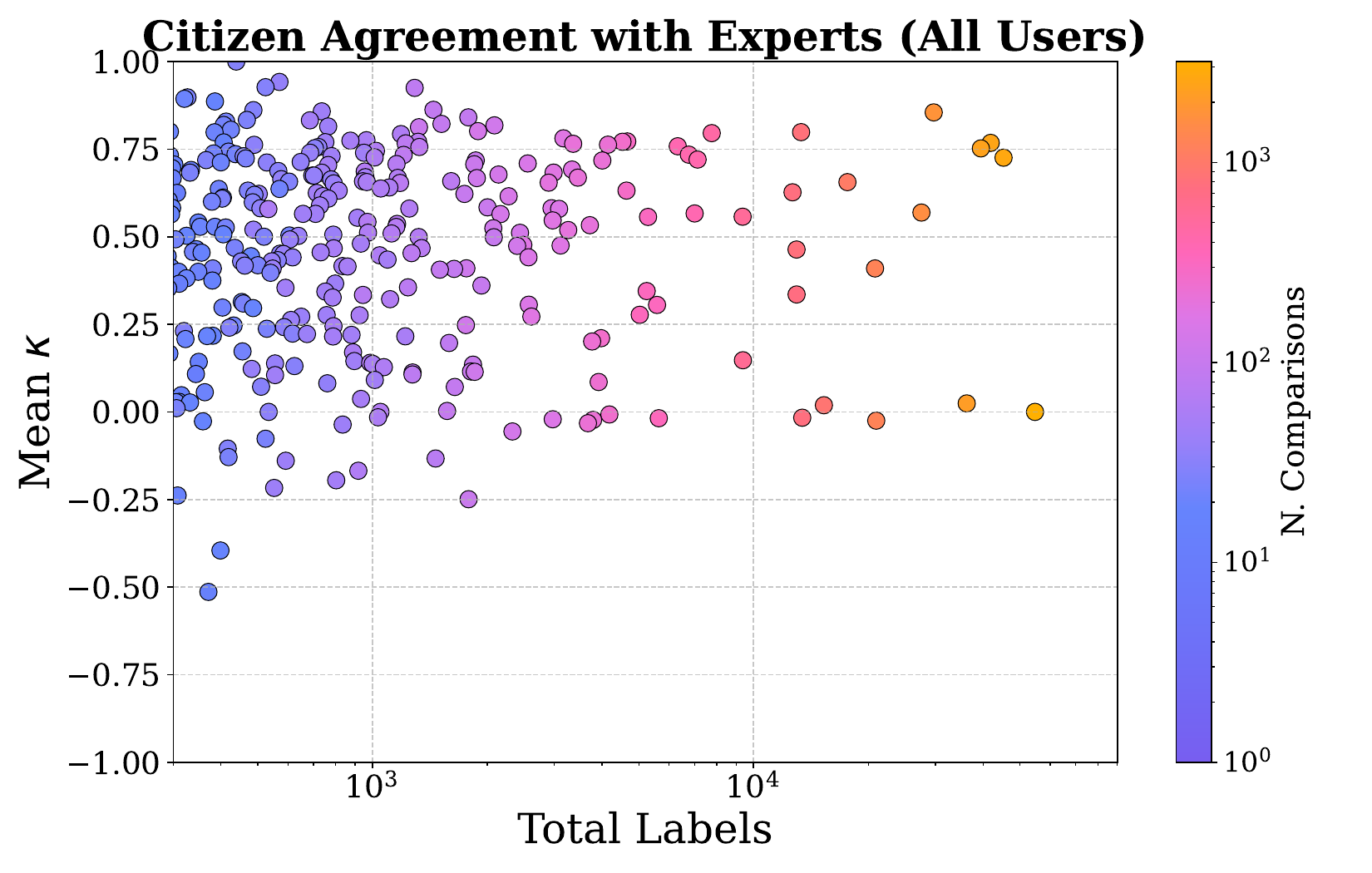}
    \caption{Users above 300 total labels.}
    \label{fig:sub2}
\end{subfigure}

\caption{Cohen's $\kappa$ for citizen scientists against expert labellers. The horizontal banding behaviour in the wider population (a) is indicative of these low-contribution users having fewer subjects that were also classified by experts (see colour bar). With only a few classifications from which to calculate $\kappa$, the metric can only take certain values. Filtering for higher overlap users (b) or high contribution users (c) we see experience (labelling volume) correlates weakly with agreement with experts, with the exception of users who label 100\% of subjects as real/bogus.}
\label{fig:0514}
\end{figure}

We can also calculate a median Cohen's $\kappa$ for citizen scientists versus experts ($\kappa_{\rm EX}$), by taking subjects for which both a citizen scientist and any expert provided classifications. The accuracy of citizen science labelling tends to increase with experience; a higher number of labels correlating with a higher $\kappa_{\rm EX}$ (Figure \ref{fig:0514}). Negative $\kappa_{\rm EX}$ values are most prominent for those with less than 100 labels, with all users who have classified over 10,000 subjects having $\kappa_{\rm EX}$ close to or greater than 0. Users with a $\kappa_{\rm EX}$ of 1 have fewer than 400 total labels, and crucially less than 10 classifications overlapping with those done by experts; it is unlikely this level of agreement would continue with a greater number of shared classifications between the users and experts. The horizontal banding for low-volume users can be attributed to the limited number of subjects available for $\kappa_{\rm EX}$ calculation. With a smaller number of possible confusion matrices, only certain discrete values of $\kappa_{\rm EX}$ are possible. This discrete banding is largely filtered out when selecting for users with more than 10 overlapping labels with experts, or those with more than 1,000 total labels. In both cases we still retain citizen scientists at $\kappa_{\rm EX} = 0$. As we are able to filter on expert $\kappa_{\rm EX}$ to obtain a more stable consensus, subjects from users with a high overlap can be used to calculate a more reliable measure of performance. If the resulting $\kappa_{\rm EX}$ is high we can be confident that they reliably agree with experts, and can trust their labelling for subjects experts have not classified. We thus want to find citizen scientists with not only a high $\kappa_{\rm EX}$, but also a high overlap in subjects with experts.

%% file: Writing/4.0_Citizen_Scientist_Analysis/4.2_Analysis_By_Subset.tex
\subsection{Analysis By Subset}

\begin{figure}[t]
\centering
 \includegraphics[width=\columnwidth]{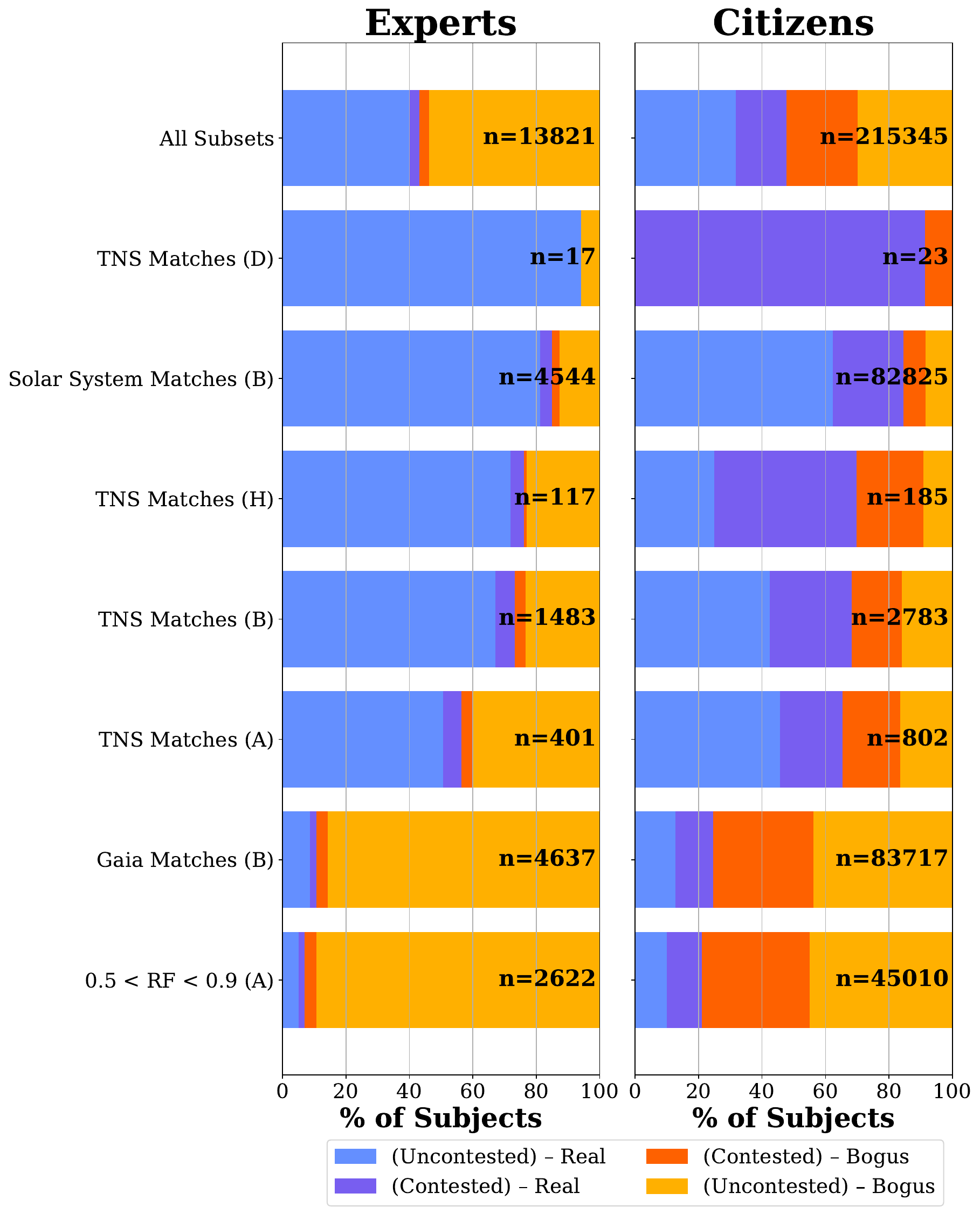}
 \caption{Subset R/B distribution for citizen scientist labellers vs expert labellers. Both groups are more likely to contest real subjects, indicating their greater difficulty to label. Overall, citizen scientists are much more likely to contest compared to experts (40\% vs. 7\%).}
 \label{fig:0521}
\end{figure}

Filtering for retired subjects in the citizen science sample, we find that the percentage assigned a real classification is 50\% (Figure \ref{fig:0521}), following from the 50\% median citizen science optimism discussed in the previous subsection. Examining the distribution by individual subsets, we find that the majority Real subsets were the Solar System and TNS crossmatches. The majority Bogus subsets were the Gaia matches, and reliability factor scores of 0.5 to 0.9. As seen in Figure \ref{fig:0510} citizen scientists are more optimistic than experts. Experts assigned 43\% of subjects Real labels, in comparison. The relatively small difference between the two groups may reflect the moderating influence of the higher contribution, higher accuracy volunteers, whose optimisms are closer to the expert median.

It is clear that citizen scientists contest subjects more often than expert labellers. For both experts and citizen scientists a contested subject is more likely to be real if the subset is majority real, and more likely to be bogus if the subset is majority bogus, though the fraction of contestations by subset is not consistent between experts and citizen scientists. Citizen scientists were much more likely to contest TNS matches, particularly TNS Matches H. We note that this subset had a mixture of positive and negative changes in brightness for real sources, which may have confused agreement.  Despite the greater degree of contestation, the R/B distribution by subset is consistent with the expert labels. The optimism is most consistent within the two most `real' subsets (TNS Matches D and Solar System Matches B). The largest differences were in the most `bogus' subsets (Gaia Matches B and $0.5 < RF <0.9$ A). 

\begin{figure}
\centering
 \includegraphics[width=0.7\columnwidth]{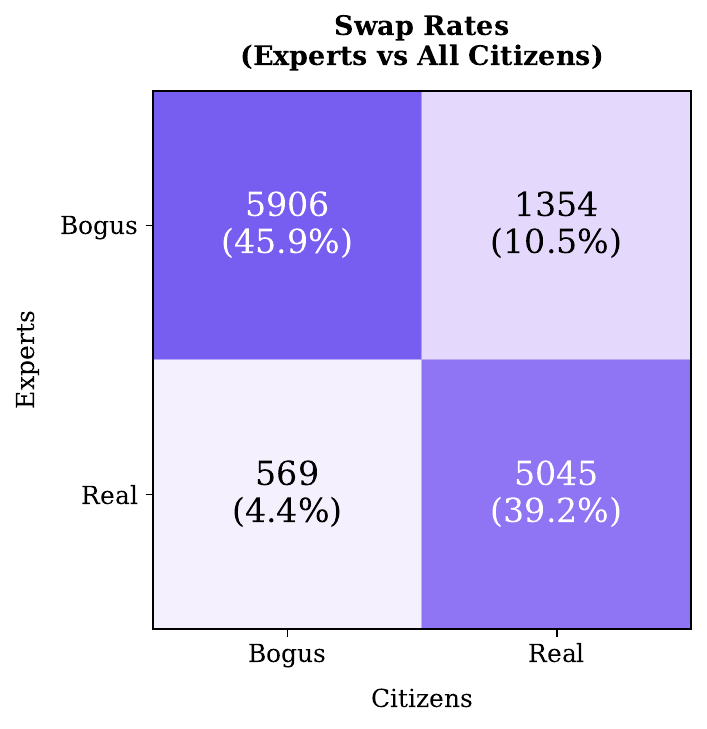}
 \caption{Swap rates between retired expert and citizen science labelled subjects. The two groups agree on the classification of 85\% of subjects, with citizen scientists being more likely to label subjects as real.}
 \label{fig:0521b}
\end{figure}

We examine swap rates between experts and citizen scientists in Figure \ref{fig:0521b}. 10.5\% of expert-labelled bogus subjects are classified as real by citizen scientists, whereas 4.4\% of expert-labelled real subjects are classified as bogus. In total experts and citizens disagree on 14.9\% of subjects, corresponding to a Cohen's $\kappa$ of 0.7 between the two groups. Despite the much higher rate of contestation between citizen scientists, substantial agreement is reached with experts via a greater number of aggregated labels.

%% file: Writing/4.0_Citizen_Scientist_Analysis/4.3_High_Agreement_Citizen_Scientists.tex
\subsection{High-Agreement Citizen Scientists}

\begin{figure*}
\centering
 \includegraphics[width=2\columnwidth]{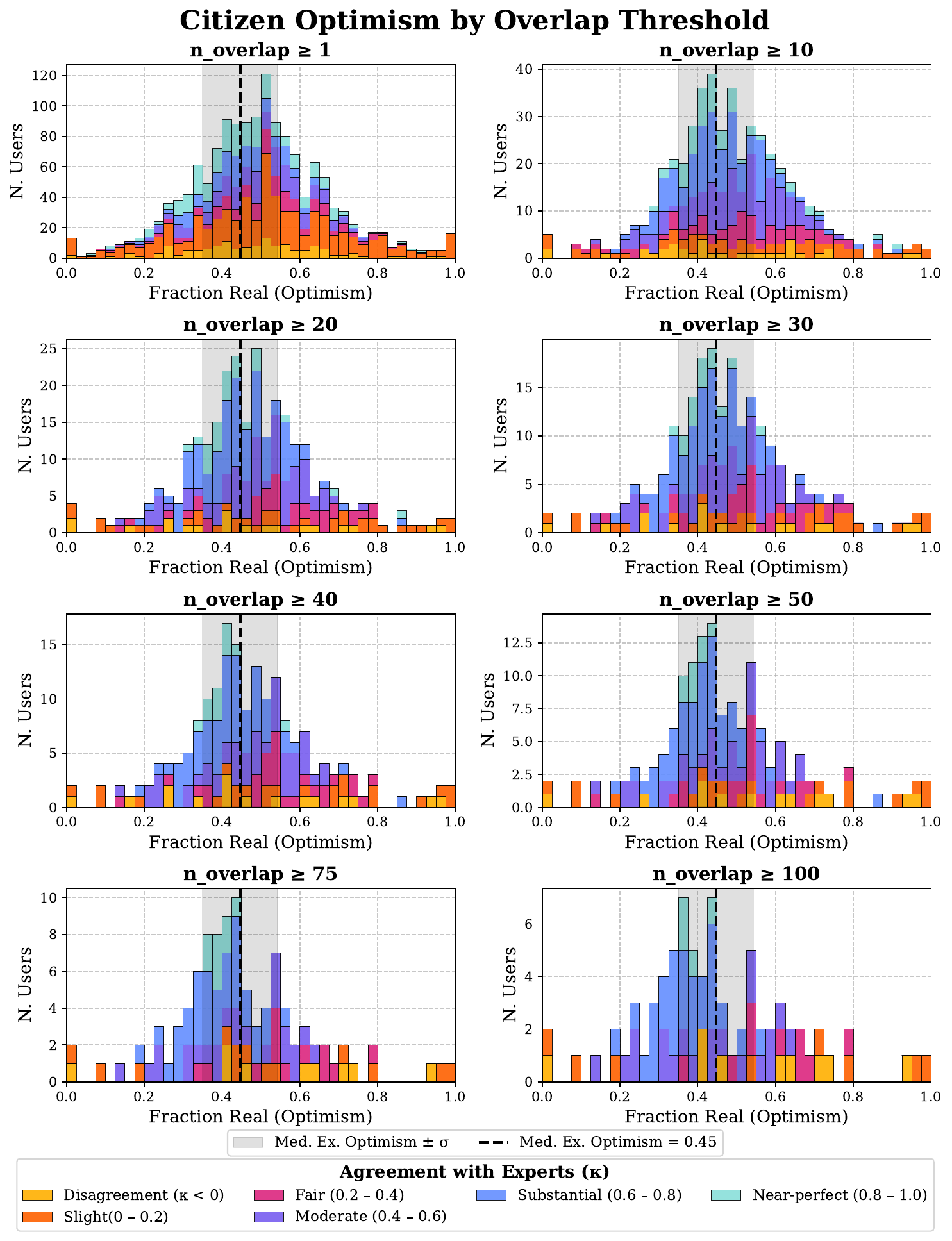}
 \caption{Citizen science optimism, stacked by kappa agreement with experts, for users with more than n overlapping labels. Calculations of $\kappa_{\rm EX}$ become more stable as the number of overlapping subjects between a citizen scientist and experts increases. Citizen scientists with greater experience tend towards greater agreement with experts, with most low-agreement volunteers being filtered out (as seen in Figure  \ref{fig:0514}).}
 \label{fig:0522}
\end{figure*}

We have seen that a high $\kappa$ between citizen scientists and experts does not necessarily correspond to true agreement where there is a low number of subjects for comparison (Figure \ref{fig:0514}). By filtering out users with a low overlap with experts, we can extract high-agreement citizen scientists with reliable $\kappa_{\rm EX}$ values (Figure \ref{fig:0522}). To avoid including users who have an apparently high and likely misleading $\kappa_{\rm EX}$ based on only a handful of objects in common, we first examine the behaviour of users as a function of their degree of overlap with experts. Increasing the minimum overlap sees the number of high-agreement users shrink significantly. We also see that the range of optimism for these high agreement users converges to the median expert optimism. As we have more overlapping cases to calculate $\kappa_{\rm EX}$ for these users, we expect to find the value more reliable. For high overlap and high agreement, citizen scientist optimism should resemble the optimism of the experts, as we observe.

For sufficiently high overlap ($n_{overlap} \geq50$) the median optimism for citizen scientists with substantial and near-perfect agreement is lower than the median optimism of the expert labellers. Citizen scientists with fair agreement and below have a higher median optimism than experts. If we consider that expert labelling behaviours in Section 4.2 indicated that bogus images were easier to identify than real ones, high-agreement users may struggle to accurately identify the more ambiguous real stamps, biasing them towards pessimism. Even as the overlap threshold increases to ($n_{overlap} \geq50$) we retain users with 0\% and 100\% optimism. At this threshold the minimum number of classifications contributed by any user is 114, rising to 1,324 at $n_{overlap} \geq100$ (median 1,854 and 3,718, respectively).

%% file: Writing/4.0_Citizen_Scientist_Analysis/4.4_Labelling_Behaviour_of_Top_Volunteers.tex
\subsection{Labelling Behaviour of Top Volunteers}

\begin{figure}[t]
\centering
 \includegraphics[width=0.8\columnwidth]{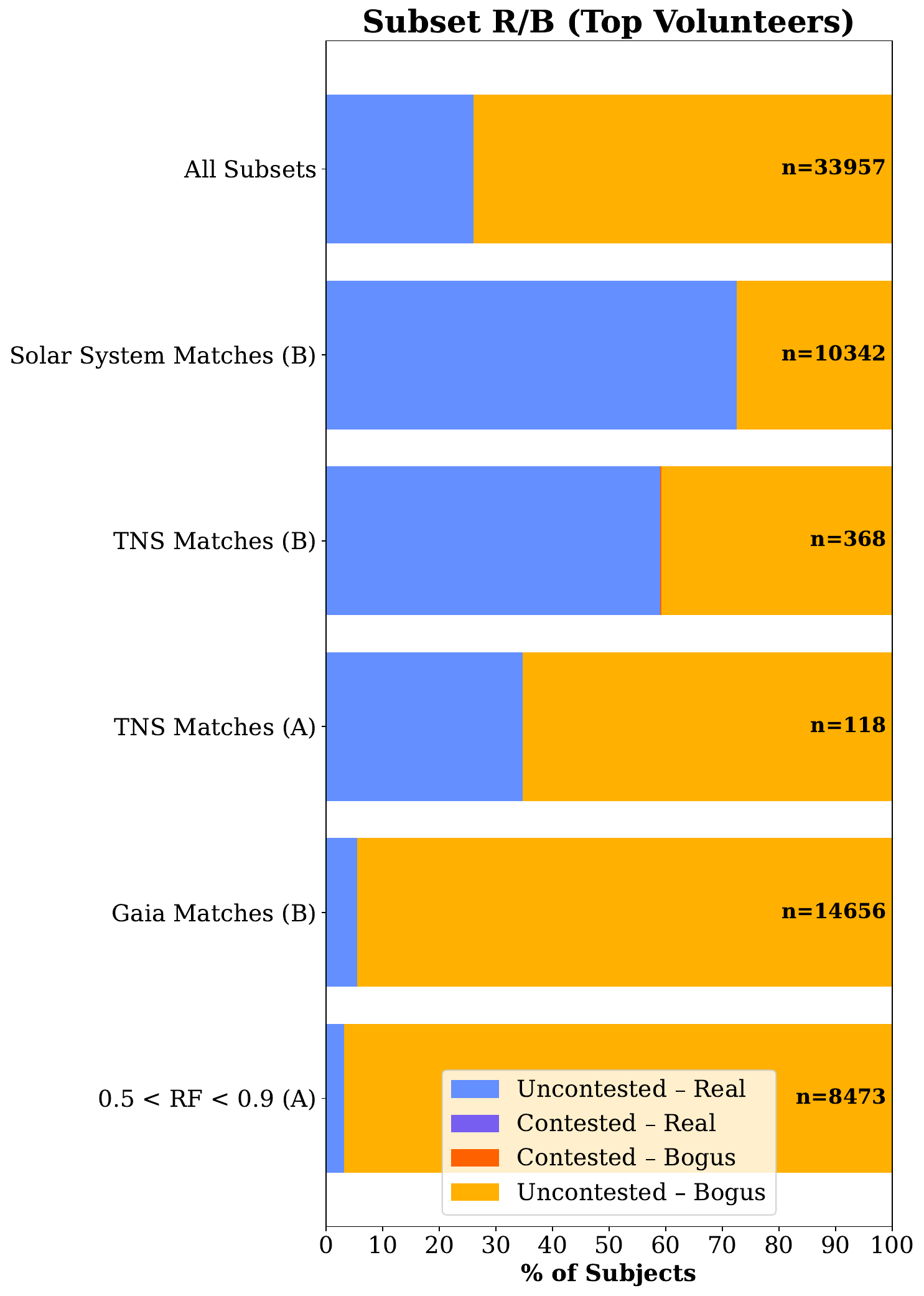}
 \caption{Subset R/B distribution for top volunteers. It is not possible to measure contestation between the eight users due to a low number of overlapping subjects between them. The overall fraction of subjects labelled as real by the top volunteers (29.3\%) is slightly lower than that of experts on the same data (33.3\%).}
 \label{fig:0527}
\end{figure}

\begin{figure}
\centering
 \includegraphics[width=0.7\columnwidth]{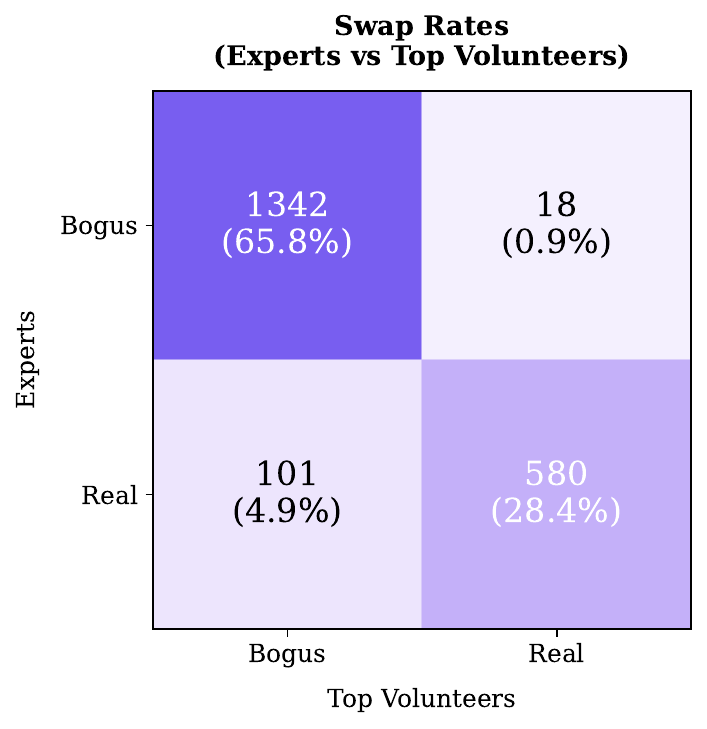}
 \caption{Swap rates between classifications by the experts and top eight citizen scientists. The two groups agree on the classification of 94\% of subjects, with the top volunteers being more likely to label subjects as bogus. In filtering for high-agreement, high-contributing volunteers the agreement rate between experts and citizen scientists has increased by 10\%.}
 \label{fig:0541}
\end{figure}

We identify users with $n_{overlap} \geq30$ and $\kappa_{\rm EX} \geq0.6$; this overlap is the point in Figure \ref{fig:sub1} at which the horizontal banding behaviour fades, with the kappa threshold indicating substantial agreement. From the resulting 87 users we select eight citizen scientists (chosen to give the same sample size as we have for the experts) with the highest number of total labels and analyse their classifications. The high-agreement citizen scientist (subsequently referred to as the `Top Volunteers') sample is significantly more pessimistic than the expert sample, with 31\% of subjects being assigned a Real label (compared to 43\% for experts on the same subsets; see Figure \ref{fig:0527}). This difference in optimism is consistent across all subsets. High-agreement, high-contributing volunteers are systematically more pessimistic than experts, which may be due to real transients being more difficult to identify. By examining swap rates between experts and the high-agreement citizen scientists (Figure \ref{fig:0541}), we see that approximately 1\% of subjects labelled by experts as bogus are labelled by the volunteers as real; a substantially smaller percentage than seen for all citizen scientists in Section 5.2. The percentage of expert-labelled real subjects that are high-agreement citizen-labelled bogus subjects is only marginally higher - 4.9\% versus 4.4\%. In total, experts and high-agreement citizen scientists agree on 94.2\% of classifications. This is a higher agreement rate than exhibited by the two highest agreement experts in Section 1 (90.5\%), corresponding to a Cohen's $\kappa$ of 0.86.

With 2500 users and 200,000 subjects, the number of overlapping subjects between a given pair of volunteers is too low to calculate a reliable pairwise $\kappa$, though the population-level agreement is high. However, where the five most similar experts have a 5\% range of optimism, the five most similar citizen scientists have a 10\% range. Taken in tandem with the lack of consistent group behaviour, we might expect that these citizen scientists could have a higher rate of contestation than experts, if we had the statistics to measure. Rather than pairwise agreement, we can analyse specific labelling behaviours over time and the inter-group agreement to obtain even higher-accuracy labels. 

%% file: Writing/4.0_Citizen_Scientist_Analysis/4.5_Top_Volunteer_Behaviour_Over_Time.tex
\subsection{Top Volunteer Behaviour Over Time}

\begin{figure}
\centering
 \includegraphics[width=1\columnwidth]{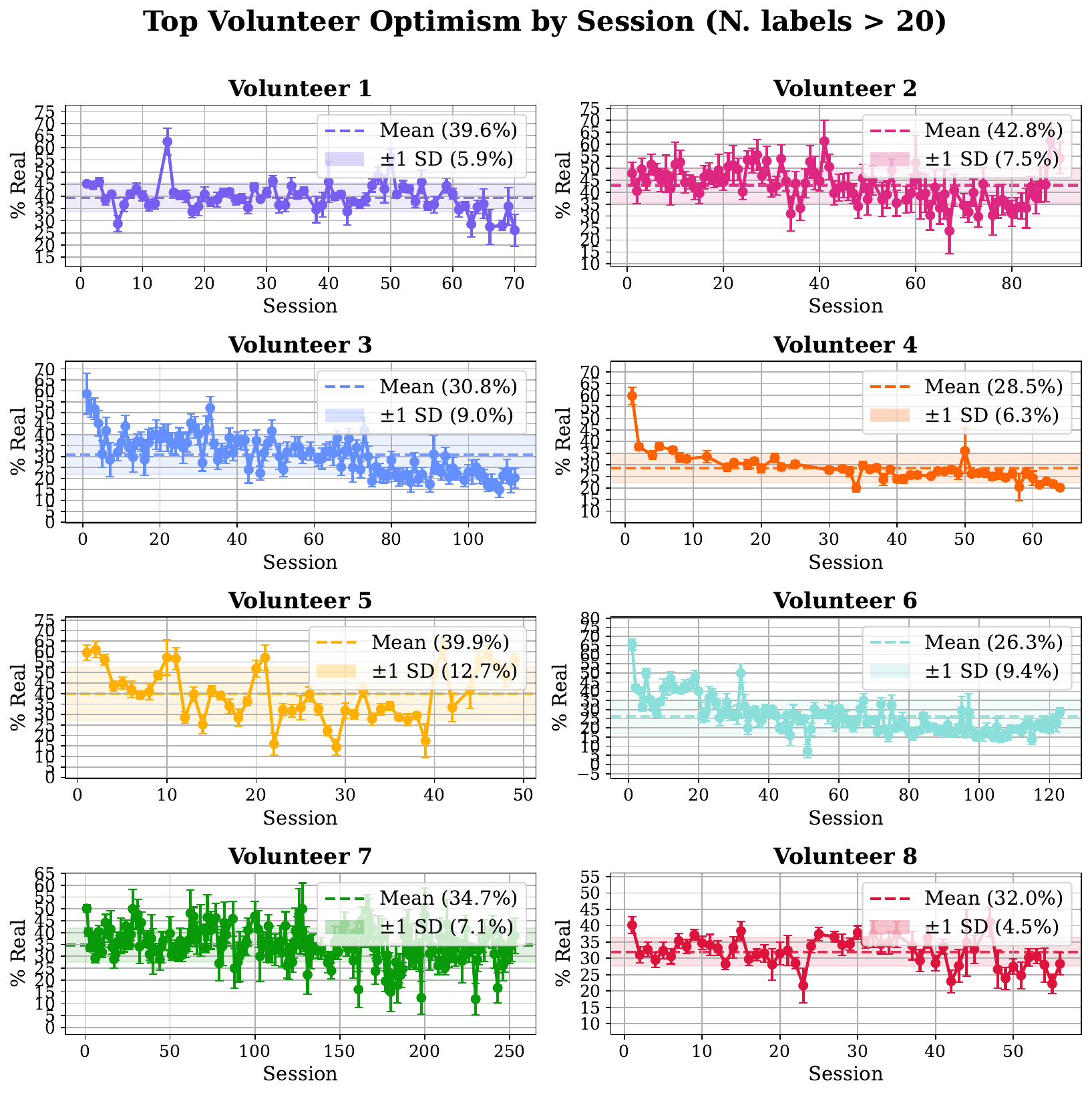}
 \caption{Top volunteer optimism by session. The volunteer optimisms start high, before decreasing as the data's behaviour is learned (i.e. that most subjects are bogus). Some users do not exhibit this learning behaviour due to prior experience in real/bogus labelling from other Zooniverse projects.}
 \label{fig:0523}
\end{figure}

We aim to select the best citizen-provided classifications to increase the training set. This requires not only selecting the best classifiers, but looking at how their labelling changes over time, to allow for the fact that these citizens are learning as they go, and not all of the labels even from a given user will be equal. It is important to consider how the evolution of a citizen scientist's labelling behaviours differ from experts, even when they exhibit high overall agreement. Analysing the behaviour of the top volunteers over time, we see that they show a greater evolution in behaviour compared to experts, and greater variance between users. Rather than displaying consistent group behaviour, different citizen scientists become either more optimistic, more pessimistic, or remain the same over time (Figure \ref{fig:0523}).

The volunteer behaviours are less consistent than experts. The citizen scientists take more time to adapt to the data and determine the underlying class distribution, and will view a number of subjects during this process. Many citizen scientists appear to learn that the majority of subjects are bogus, and correct for this. Experts take a much shorter time to reach a consistent behaviour, and do not typically change their labelling strategy once one has been established. The only exceptions for this are the Expert Users Alpha and Beta, who were the first to review the data, and discussed their findings with the rest of the group. As the experts work closely together, it is expected that their behaviours will take less time to converge, as identified patterns can be shared with the rest of the group.

\begin{figure}
    \centering

    \begin{subfigure}{1\columnwidth}
        \centering
        \includegraphics[width=\linewidth]{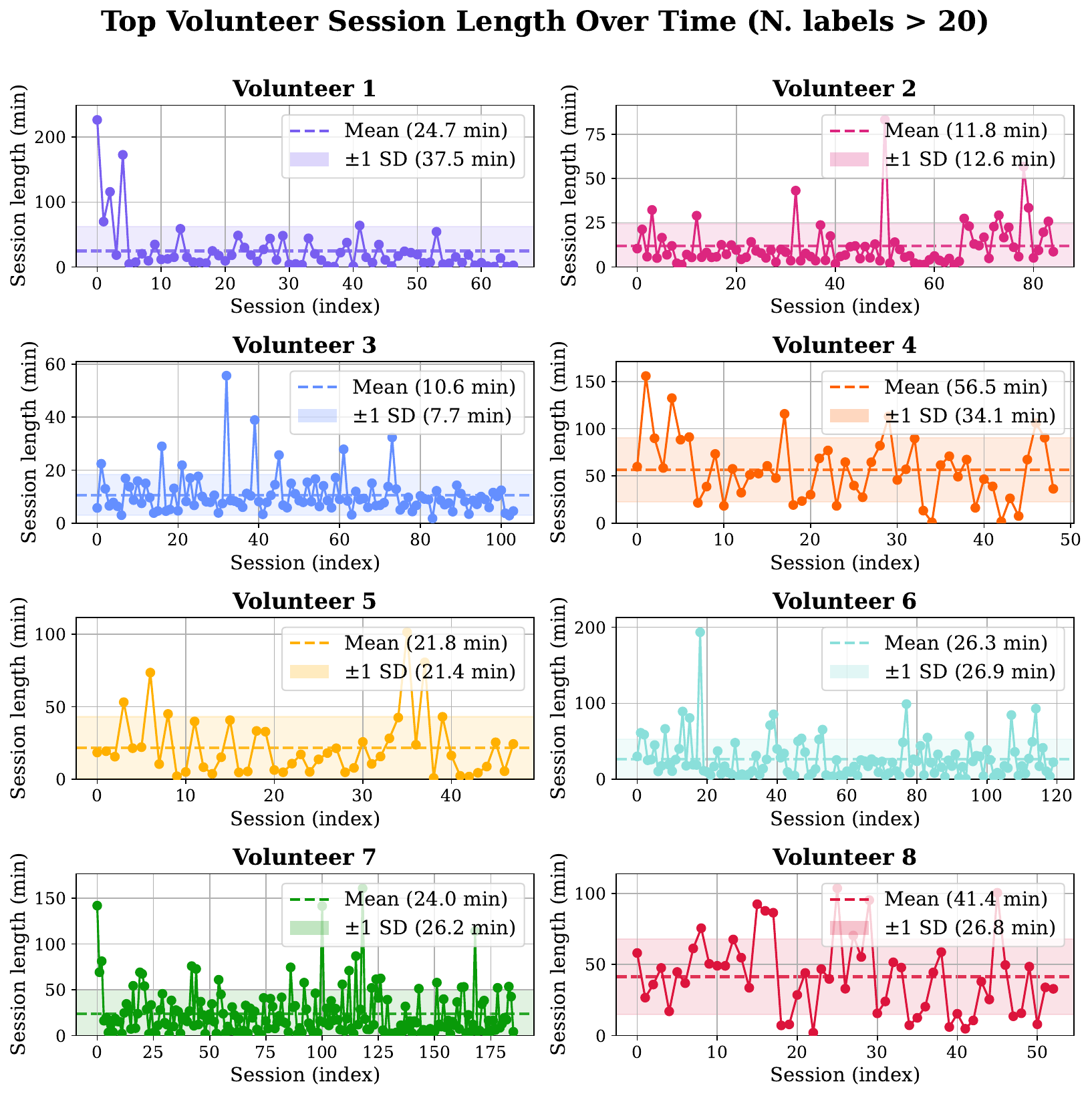}
        \caption{Session length over time for top volunteers.}
        \label{fig:0524a}
    \end{subfigure}

    \begin{subfigure}{1\columnwidth}
        \centering
        \includegraphics[width=\linewidth]{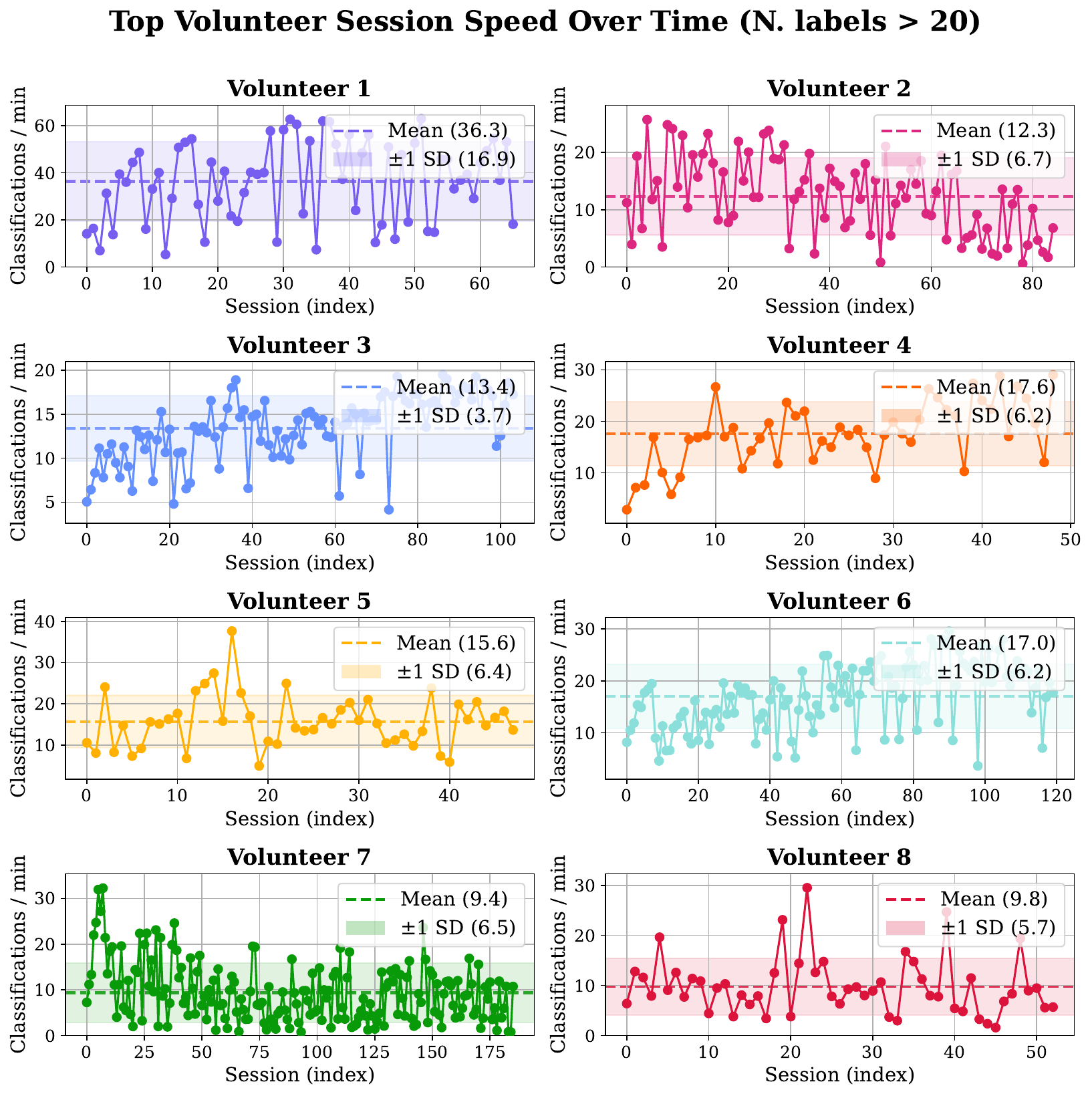}
        \caption{Classification speed over time for top volunteers}
        \label{fig:0525}
    \end{subfigure}

    \caption{Total classifications per session and classification speed over time for top volunteers. As with experts, volunteers exhibit a wide range of session lengths. Several volunteers increase their classification speed as they become more experienced with the data.}
    \label{fig:0524}
\end{figure}

Multiple volunteers exhibit evidence of `learning' the data as they continue labelling (Figure \ref{fig:0523}). Volunteer 3, Volunteer 5, and Volunteer 6 begin with high optimism before quickly settling at a much lower level. Consequently, an examination of their $\kappa_{EX}$ shows low initial agreement followed by an increase to substantial agreement as they become more pessimistic. Interestingly, Volunteer 3 was able to pick up on the behaviour of the data despite short session lengths, only rarely spending more than 20 minutes classifying at a time (Figure \ref{fig:0524}). Other volunteers did not show any substantial change to their agreement over time; Volunteer 1 and Volunteer 7, who kept to substantial agreement or higher throughout their labelling, maintained steady optimisms and did not show clear signs of learning. Further investigation found that these users have experience with previous transient image stamp classification projects on Zooniverse, indicating a reliance on previous heuristics to provide accurate labels for this task. 

\begin{figure}
\centering
 \includegraphics[width=1\columnwidth]{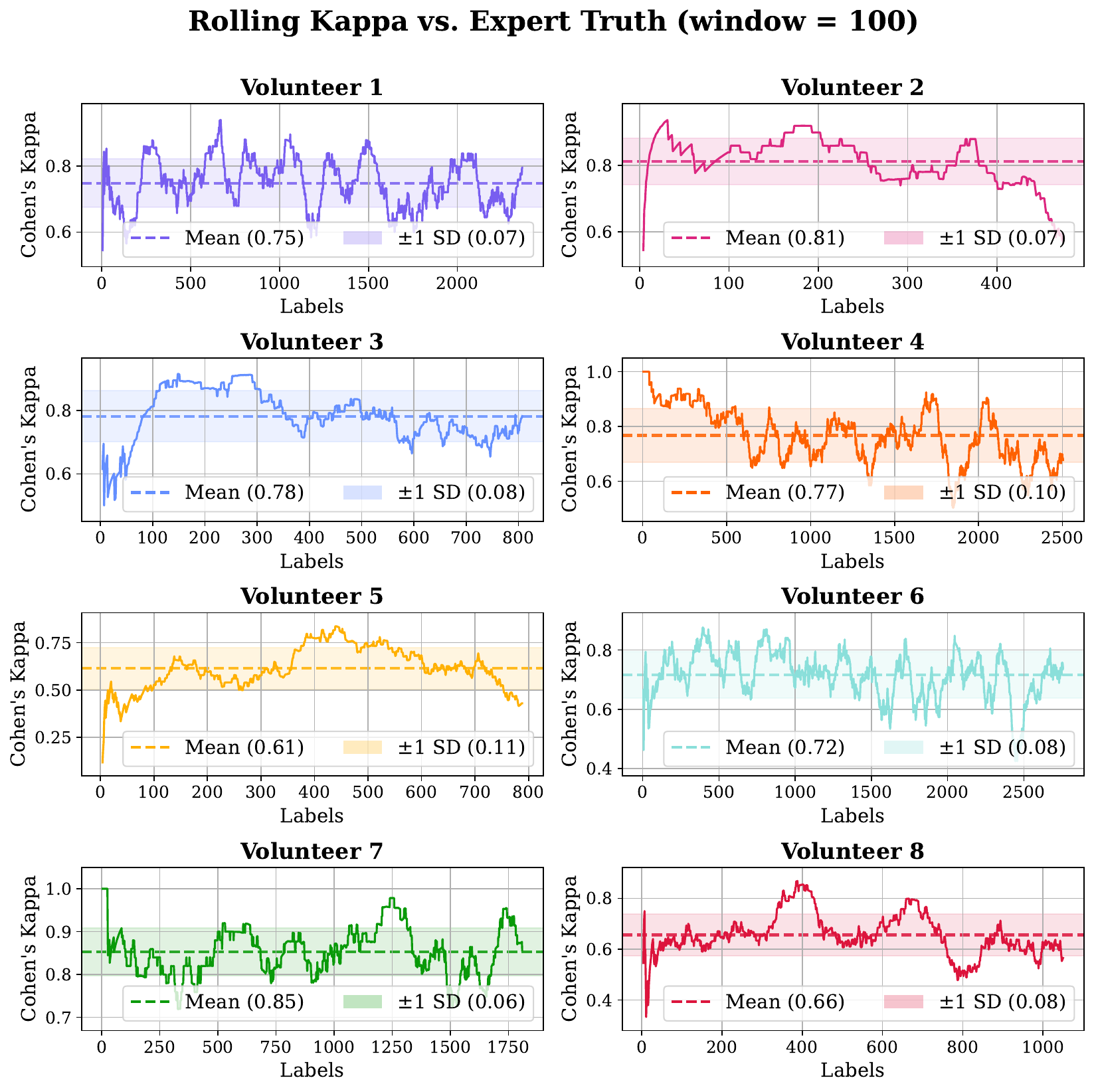}
 \caption{Top volunteer kappa with experts over time, calculated from the user's previous 100 classifications. Some users exhibit clear learning behaviour where they increase their agreement with experts as more experience is gained.}
 \label{fig:0526}
\end{figure}

Many volunteers, upon learning that the majority of subjects are bogus, appear to `overcorrect' for this new knowledge and become overly-pessimistic as a result. Volunteer 3 and Volunteer 4 exhibit `step-changes' to greater pessimism towards the end of their labelling; potentially as they come to over-rely on their learned knowledge. This over-reliance is linked to a decrease in $\kappa_{EX}$ (Figure \ref{fig:0526}), as their pessimism surpasses the experts, and also an increase in classification speed -- with volunteers spending less time on individual subjects, this may explain their over-reliance on heuristics. Volunteer 2 and Volunteer 5, in contrast, become much more optimistic towards the end of their labelling, which drives down their agreement rates. 

Several volunteers exhibit periods of consistent, high-agreement labelling between this learning behaviour and subsequent overcorrections. Volunteer 3, Volunteer 7, and Volunteer 2 show plateaus in their agreement with little variation in their session optimism, speed or contribution during this time. Volunteer 8 shows similar behaviours to Volunteer 5, both showing little change in behaviour over time while also struggling to converge to the expert consensus. The volunteer shows momentary periods of high agreement, which bolsters the overall $\kappa_{EX}$, but is largely independent of any long-term evolution or learning pattern. 

The top eight volunteer users are not the eight highest agreement users; the latter do not contribute enough labels to build a substantial training set for the reliability factor, though the user Volunteer 7 appears in both groups. While high contributing users are essential for obtaining a high number of `reliable' classifications, there are several factors to consider:

\begin{itemize}
    \item Within a user's labelling history, classifications should be selected from sustained periods of high agreement, provided these are part of a wider trend that indicates the user has developed expertise. If a volunteer exhibits only brief spikes of high $\kappa_{EX}$ labelling that do not indicate a learning of the data, as with Volunteer 8 and Volunteer 5, we cannot assume they have enough knowledge to take their other labels (even within those spikes) as reliable.

    \item For users who have `learned' the underlying class distribution, classifications should be ignored from their early period of learning when the $\kappa_{EX}$ has not stabilised. Likewise, should a divergence from stable behaviour occur as with Volunteer 3, Volunteer 4, and Volunteer 6, the labels assigned during it should be ignored.

    \item For users who exhibit high, stable agreement and little to no learning/overcorrection phases, there is still a risk of introducing systematic biases to the data -- as is the case with Volunteer 1, who is more pessimistic than the majority of experts on the overlapping data. This could be mitigated at the user-level filtering stage by selecting for citizen scientists within a given range of optimism.
    
\end{itemize}

Running the same filtering based on agreement against the `gold standard' expert classifications shows no significant change to the makeup or behaviours of the top eight citizen scientists; though the number of subjects in the expert labelled data is halved, the high-contributing volunteers still have enough overlap for high-confidence kappa calculation, and labelling behaviours between gold and silver standard experts remain similar enough for the same citizen scientists to be selected. 

%% file: Writing/4.0_Citizen_Scientist_Analysis/4.6_Recommendations.tex
\subsection{Recommendations and Practical Considerations}

It is useful to consider how we may extract reliable citizen science labels without first obtaining expert labels for comparison. We have examined the learning behaviours of volunteers by observing their increase in $\kappa$ over time; as discussed in Section 4.3, volunteers with high $\kappa_{\rm EX}$ have optimisms close to the expert median. A volunteer whose optimism converges towards the expected real fraction is likely to be improving in accuracy. Convergence to an accurate optimism is associated with a speeding up in classification rate as the user becomes more comfortable with their own heuristics. We can identify a number of metrics examined within this paper that would assist in identifying reliable volunteer labels.

The optimism of a user can prove an indication of agreement, provided that the real/bogus ratio of the data is roughly known. In our case - in which we aimed to provide citizen scientists with a 50-50 ratio - we saw that accurate volunteers tended towards this optimism, or slightly lower. Identifying users who fall within a $\sim\pm10\%$ range of the anticipated real fraction is the most important step for filtering out unreliable labels. We have noted that the highest agreement volunteers tend to be more pessimistic than experts, so prioritising those below the expected optimism may also be useful. A key necessity is that this understanding of the data must be held by those setting the optimism threshold; without a broad awareness of the true ratio, we cannot extract accurate labels.

\begin{figure}
    \centering

    \begin{subfigure}{1\columnwidth}
        \centering
        \includegraphics[width=\linewidth]{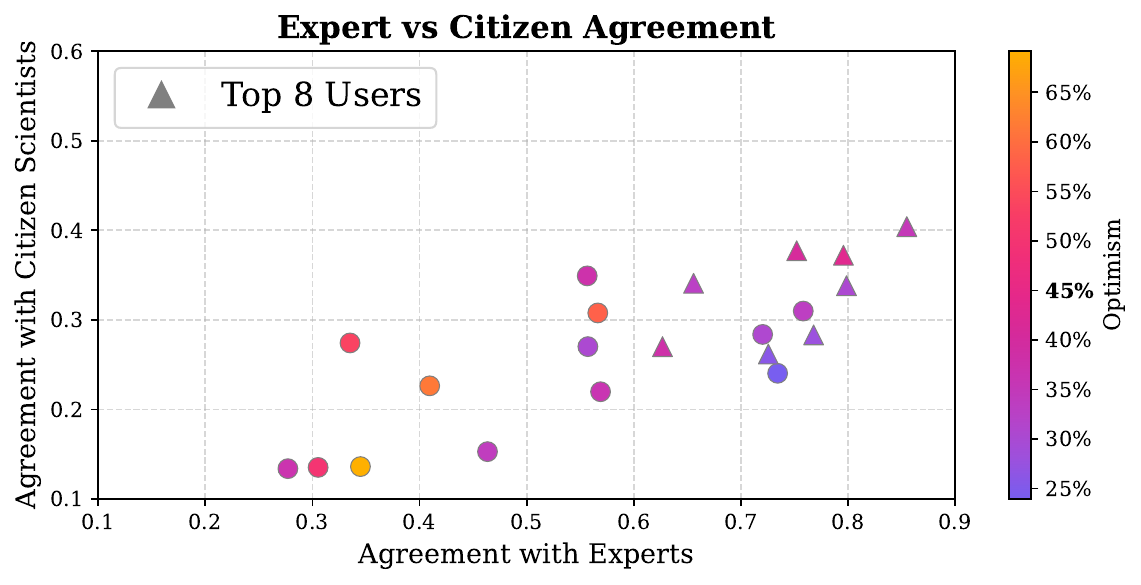}
        \caption{$\kappa_{\rm CS,all}$ vs $\kappa_{EX}$ for citizen scientists with more than 5000 labels and $\kappa_{\rm CS,all}> 0.1$, where $\kappa_{\rm CS,all}$ has been calculated as agreement with all other citizen scientists who contributed to the zooniverse project. The stronger a volunteer's agreement with other volunteers, the stronger their agreement with experts.}
        \label{fig:0531}
    \end{subfigure}

    \begin{subfigure}{1\columnwidth}
        \centering
        \includegraphics[width=\linewidth]{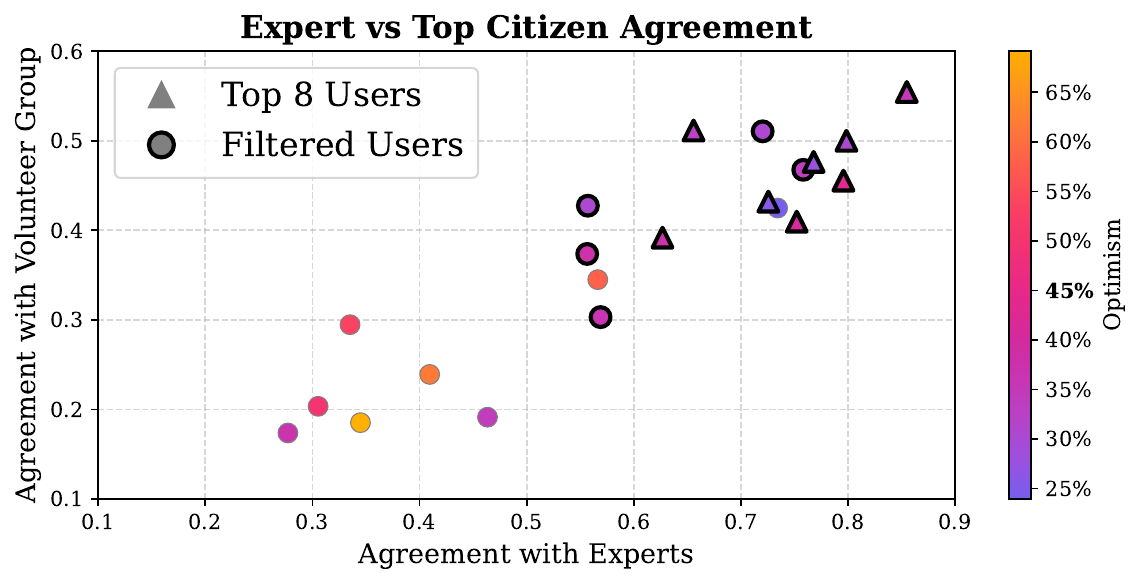}
        \caption{$\kappa_{\rm CS,pass}$ vs $\kappa_{\rm EX}$ for citizen scientists with more than 5000 labels and $\kappa_{\rm CS,all} > 0.1$, where $\kappa_{\rm CS,pass}$ has been calculated as agreement with the other citizen scientists in the plot.  The stronger a volunteer's agreement with other volunteers, the stronger their agreement with experts.}
        \label{fig:0532}
    \end{subfigure}

    \caption{$\kappa_{\rm CS}$ vs $\kappa_{\rm EX}$ for citizen scientists with more than 5000 labels and $\kappa_{\rm CS} > 0.1$. Filtering can be applied based on their inter-group agreement and their optimism to replicate calculation of accuracy in cases where expert labels aren't available.}
    \label{fig:0530}
\end{figure}

We highlight the top 8 volunteers in Figure \ref{fig:0530}, and see them to be high-contributing compared to the rest of the citizen science population. Filtering on total number of labels and their optimism will largely isolate the top \textit{n} volunteers without the need to calculate agreement against experts.  As an example, we filter on volunteers above 5000 labels and an inter-volunteer agreement of 0.1, which returns an additional 13 users on top of our 8 examined previously. Of these 21 users, four show less than moderate agreement with experts ($\kappa_{\rm EX} < 0.4$), six show moderate agreement ($0.4 < \kappa_{\rm EX} < 0.6$), and eleven show substantial agreement or higher ($\kappa_{\rm EX} > 0.6$). As shown in Figure \ref{fig:0531}, this expert agreement for high-contributing volunteers does correlate to their agreement with the wider citizen scientist population. Applying a cut  to select citizen scientists with $\kappa_{\rm CS} > 0.25$ leaves 14 volunteers; one of which has $\kappa_{\rm EX} < 0.4$, and three of which have $\kappa_{\rm EX} < 0.6$. If we remove users with optimism greater than 55\% (i.e. overly optimistic labellers), we remove the lowest agreement volunteer, and another with $\kappa_{\rm EX} = 0.57$. 

In cases where filtering has been applied to acquire the top contributing, positive $\kappa_{CS}$ volunteers, but the approximate real/bogus ratio of the data is not known, further calculation of agreement may be applied. By recalculating agreement between filtered users, it will be possible to identify outlier volunteers who tend to disagree more with the majority. We do this for our top 21 users, and find their $\kappa_{CS}$ increases (Figure \ref{fig:0532}). The higher a user's $\kappa_{EX}$, the higher their increase in $\kappa_{CS}$. We can now apply a filter at $\kappa_{CS,pass} = 0.3$, Optimism $\pm1\sigma_{\rm CS,pass}\%$ to remove all users below  $\kappa_{EX} = 0.5$ and one user above it. We are left with 270,110 user labels, against the 154,498 expert labels.

We recommend that these high-quality labels provided by the above threshold be used in the training of the LSST reliability factor, augmented with the expert labels. The $\kappa_{\rm CS}$ and optimism thresholds can be adjusted depending on reliability factor performance; in addition, further calibration of the dataset can be achieved by isolating consistent behavioural periods for individual volunteers, as discussed above. Session speed and a stable optimism can indicate the volunteer is confident with the data, if taken in tandem with a high consensus with other high-contributing users. Ongoing labelling efforts by the citizen scientists will increase the number of users who can be identified as high-accuracy, even in the absence of further expert labelling. Further work may also be done to iterate the process of identifying expertise, by identifying a high-agreement, high-contributing citizen science group as a gold standard against which other volunteers' $\kappa$ can be calculated in the same way that we calculated $\kappa_{EX}$ against an expert consensus. We can then identify users above a certain $\kappa_{CS}$ threshold for which the final classifications of objects does not substantially change, allowing us to retain as many labels as possible. Given the greater number of volunteers than experts, and the greater average number of volunteers to view a given subject than compared to experts, citizen scientists may be more likely to have a higher $n_{overlap}$ with a citizen scientist gold standard than they do with an expert gold standard. We would then be able to retain labels from those volunteers who view fewer subjects, while maintaining narrow confidence intervals for their $\kappa$. This provides both an alternative to consensus-based user weighting as seen in projects such as Galaxy Zoo \citep{Lintott2008,fortson2011,Simmons2017} while maximising the use of volunteer effort.

%We see top users speed up and slow down throughout their labelling. Identifying users who fall within the above optimism range, who increase in their classification speed over their first few sessions, can be used to obtain labels made after a period of learning more about the data. We can also identify decreases in speed - as with Mayahn - which we associated with decreases in accuracy; perhaps as users lose interest in the task. We have pointed out some users who remain consistent in their classification speed, who have also participated in similar citizen science tasks. Identifying users who have provided labels for other datasets may also help increase our reliable label set; likewise, we may want to identify whether these users show any speed changes as they spend more time with this data and begin to apply a more specific approach. With reliable volunteers and experts, an increase in speed often translated to an increase in pessimism as they relied more on their prior knowledge. Identifying users who are classifying fast enough that this occurs may be useful in removing less-accurate labels from otherwise reliable sets. 

%% file: Writing/5.0_Conclusion/5.0_Conclusion.tex
In this paper, we have applied a citizen science approach to obtain labelled data for training of a real/bogus machine learning algorithm to be applied in LSST, and compared the accuracy of these citizen scientists against expert-labelled data. We have shown that citizen scientists can be identified whose real/bogus classifications reliably replicate expert-level labels, and that a measurement of volunteer Cohen's $\kappa$ against an expert consensus provides an intuitive and lightweight indicator of volunteer experience and reliability.

Experts showed a high degree of agreement with each other, with 13 of the 28 unique pairings exhibiting substantial agreement or higher, and only 2 showing less than moderate agreement. We identify two subgroups within the expert users - a set of five experts who agree significantly with each other, and have a range of optimisms between 25\% and 30\%, and three users who tend to agree less with this group and have much higher or lower optimisms. These behaviours are consistent across time, with experts taking little to no time to establish a steady labelling strategy. Experts are not likely to disagree on a subject's classification -- only 5.5\% of all triplet stamps labelled required a third expert. 

Citizen scientists, in comparison, are much more likely to contest, with 40\% of subjects requiring additional labelling. Agreement between citizen scientists is much more variable, with a greater number of pairings exhibiting `chance' agreement - in particular, a subgroup of citizen scientists only display agreement from labelling substantial numbers of subjects as only real or only bogus. Accordingly, the citizen science group has a much wider range of optimism compared to experts, with most tending to an optimism of $\sim45\%$. We selected the eight highest-contributing citizen scientists with $\kappa_{EX} > 0.6$ and more than 30 subjects that had also been examined in the expert pipeline (indicating that the calculated kappa is a reliable measurement). These users show a much wider range of optimisms and behaviours compared to the eight experts, being more pessimistic, but also exhibiting greater changes in labelling behaviour over time as they become more experienced with the data. 

Retraining of the model is ongoing, with the latest results found in \cite{Acero-Cuellar2026}. It is expected that improved reliability factors will be implemented within the Rubin alert pipeline as more expert-like citizen science labels are extracted from the data, or are obtained from further Zooniverse classifications. Experts labelled data from many subsets that were not released to citizen scientists. Discussions are ongoing regarding whether to release these subsets to the volunteers, or to obtain more recent stamps from LSSTCam and request further labels from both groups. Future retraining of the RF may be required as the survey ages and the feature space drifts from the training data \citep[e.g.][]{Weston2024}. 

We identify four practical considerations for label extraction from reliable citizen scientists: 

\begin{itemize}
    \item Reliable citizen scientists tend to make greater labelling contributions, which also allows for agreement (with experts where available and with other citizen scientists) to be calculated reliably from a high number of classifications.

    \item For high-contributing citizen scientists agreement within the group correlates with accuracy against experts. In the absence of an expert set to directly calculate $\kappa$, the inter-group agreement can be used as a proxy.

    \item In cases where an approximate real/bogus ratio is known, users can be filtered on by their optimism to identify outliers in the group. Alternatively users can be filtered by the deviation from the group's median optimism. 

    \item Where further filtering is needed, classifications may be drawn from sustained periods of high agreement rather than brief spikes. In particular, labels from early learning phases could be excluded.
    
\end{itemize}

 Avenues for future research would be to perform this extraction of data from labelling sessions of consistent behaviour from these reliable users, to obtain data with closer convergence to the expert-established consensus. In addition, further examination of the subset contestation rates may assist in determining the difficulty of labelling specific subjects.